\documentclass[lettersize,journal]{IEEEtran}

\usepackage{easyReview}

\usepackage{amsmath,amsfonts}
\usepackage{algorithmic}
\usepackage{algorithm}
\usepackage{array}
\usepackage{textcomp}
\usepackage{stfloats}
\usepackage{url}
\usepackage{verbatim}
\usepackage{graphicx}
\usepackage{cite}
\usepackage{multirow}
\usepackage{booktabs}
\usepackage{color}
\usepackage{subcaption}
\usepackage{titlesec}

\usepackage{afterpage}

\usepackage{hyperref}
\hypersetup{%
	unicode=true,      
	pdffitwindow=true, 
	pdfnewwindow=true, 
	pdfkeywords={},    
	colorlinks=true,   
	linkcolor=black,   
	citecolor=black,   
	filecolor=black,   
	urlcolor=black,    
	pdftitle={A Parallel Architecture and Implementation for Near-Lossless Hyperspectral Image Compression Based on CCSDS 123.0-B-2 with Scalable Data-Rate Performance},
	pdfauthor={Panagiotis Chatziantoniou},
	pdfsubject={A Parallel Architecture and Implementation for Near-Lossless Hyperspectral Image Compression Based on CCSDS 123.0-B-2 with Scalable Data-Rate Performance},
	pdfauthor={Panagiotis Chatziantoniou},
	pdfkeywords={CCSDS 123, FPGA, Hardware Accelerator, Hybrid Entropy Coder, Hyperspectral Imaging, IP Core, Near-Lossless Compression, On-Board Data Systems, Parallelization},
	pdfproducer={pdfLaTeX},
	pdfcreator={pdfLaTeX}
}

\newcommand\T{\rule{0pt}{2.6ex}}       
\newcommand\B{\rule[-1.2ex]{0pt}{0pt}} 

\begin{document}
	
	\title{A Parallel Architecture and Implementation for Near-Lossless Hyperspectral Image Compression Based on CCSDS 123.0-B-2 with Scalable Data-Rate Performance}
	
	\author{Panagiotis Chatziantoniou, Antonis Tsigkanos,~\IEEEmembership{Member,~IEEE,} Dimitris Theodoropoulos,~\IEEEmembership{Member,~IEEE,} Nektarios Kranitis,~\IEEEmembership{Senior Member,~IEEE,} and Antonis Paschalis,~\IEEEmembership{Member,~IEEE,}
		\thanks{Manuscript received XX XX, XXXX; revised XX XX, XXXX.}
		\thanks{This work was supported in part by the Hellenic Foundation for Research and Innovation (HFRI) and the General Secretariat for Research and Technology (GSRT) http://dx.doi.org/10.13039/501100003448 under the 1st call for H.F.R.I for the support of Post-doctoral Researchers under Grant 990, and in part by the European Union’s Horizon 2020 research and innovation programme under Grant 776151. \itshape (Corresponding author: P. Chatziantoniou)}
		\thanks{Panagiotis Chatziantoniou, Antonis Tsigkanos, Dimitris Theodoropoulos and Antonis Paschalis are with the Department of Informatics and Telecommunications, National and Kapodistrian University of Athens, 15772 Athens, Greece, E-mail: (pachatzi@di.uoa.gr; antts@di.uoa.gr; theodimitris@di.uoa.gr;  paschalis@di.uoa.gr)}
		\thanks{Nektarios Kranitis is with the Department of Aerospace Science and Technology, National and Kapodistrian University of Athens, 34400, Psahna Evias, Greece, E-mail: (nkran@aerospace.uoa.gr).}}
	
	\markboth{IEEE TRANSACTIONS ON VERY LARGE SCALE INTEGRATION (VLSI) SYSTEMS,~Vol.~XX, No.~X, XX~XXXX}%
	{Chatziantoniou \MakeLowercase{\textit{et al.}}: A Parallel Architecture and Implementation for Near-Lossless Hyperspectral Image Compression Based on CCSDS 123.0-B-2 with Scalable Data-Rate Performance}
	
	
	\maketitle
	
	\begin{abstract}
		Hyperspectral and multispectral imaging maintains a crucial role in remote sensing technology for Earth Observation missions. However the huge volume of produced data require compression for storage and downlink transmission.
		In 2019, the Consultative Committee for Space Data Systems (CCSDS) released the CCSDS 123.0-B-2 recommended standard, allowing near-lossless compression, through a closed-loop quantizer, by introducing a Hybrid Entropy Coder option.
		However, the in-loop quantizer introduced additional data dependencies constituting a throughput performance bottleneck.
		This contribution addresses the need for high data-rate on-board compression by presenting an efficient parallel architecture and hardware implementation based on CCSDS 123.0-B-2. It bypasses the throughput performance bottleneck with an external, hardware-efficient quantizer while maintaining competitive quality near-lossless functionality with compatibility to the CCSDS standard.
		The parallel architecture leverages segmentation along the X-axis of the spectral cube, enabling scalable data-rate performance with constant embedded memory footprint.
		The introduced architecture is implemented in VHDL indicatively targeting Xilinx Kintex UltraScale technology, validated and demonstrated using state-of-the-art SpaceFibre serial link interface IP Cores and test equipment, achieving very high code coverage.
		A single Hyperspectral Compression Engine (HCE) achieves throughput performance of 285 MSamples/s (4.56 Gbps) at 1.68W, while six parallel HCEs reach 1590 MSamples/s (25.44 Gbps) at 6.12W, measured on a full breadboard system.
		Maximum performance only depends on image dimensions, available FPGA resources and high-speed serial interface technology. 
		To the best of our knowledge, this implementation achieves the highest data-rate performance for near-lossless compression based on CCSDS 123.0-B-2 implemented in FPGA technology suitable for next-generation institutional missions.
	\end{abstract}
	
	
	\section{INTRODUCTION}
	Hyperspectral imaging is a crucial technology for remote sensing. However, the rapid growth in hyperspectral image data volume, which may reach several terabytes per orbit, and instrument data-rates (from 10's of Tb/day to expected 1000 Tb/day ten years after deployment), compete with the limited available on-board storage resources and downlink bandwidth. Therefore, compressing hyperspectral image data has become a critical on-board data processing task. Near-lossless compression is a quality-controlled technique where the absolute maximum error between each pixel of the original and reconstructed image is limited by a user-defined value, usually below the sensor noise level.
	
	To satisfy the high compression demands, in 2019 the Multispectral Hyperspectral Data Compression (SLS-MHDC) Working Group of the Consultative Committee for Space Data Systems (CCSDS) released the Issue 2 "Low-Complexity Lossless and Near-Lossless Multispectral and Hyperspectral Image Compression" standard CCSDS 123.0-B-2~\cite{ccsds123_b2_blue_book}. The updated issue improves on its lossless predecessor, CCSDS 123.0-B-1~\cite{ccsds123_b1_blue_book}, by introducing near-lossless compression capability with user-defined absolute and/or relative error limits using an internal, closed-loop quantizer. It also introduces a Hybrid Entropy Coder option, that is able to achieve higher compression data rates in the presence of low-entropy data. 
	
	However, the internal quantizer of the near-lossless prediction of CCSDS 123.0-B-2 introduces additional data dependencies, resulting to a data-rate performance bottleneck for the near-lossless option. On the other hand, the Hybrid Entropy Coder, as was firstly implemented in~\cite{chatziantoniou_taes_2022}, offers high data-rate performance by providing one sample-per-cycle and achieving 305 MSamples/s (4.88 Gbps) of data-rate throughput. Therefore, high-data rate capabilities of the Hybrid Entropy Coder implementation seemingly cannot be matched with the impairment caused by the in-loop quantization of the Predictor.
	
	A first method addressing this performance issue, was initially introduced in~\cite{MagliTGRS2019}
	and implemented in hardware in~\cite{ros_hls_2021}. 
	In this approach the quantization step is excluded from the predictor and performed externally prior to image compression. This pre-quantization step, along with the predictor operating in lossless mode, maintains near-lossless compression, achieving similar rate-distortion performance to the CCSDS 123.0-B-2 standard for the AVIRIS sensor for data-rates above 2 bits-per-pixel, while also enables for high data-rate implementations. 	
	
	Another approach, outlined in~\cite{bascones2022}, involves a diagonal re-ordering of image pixels to eliminate the data dependencies of the predictor's loop. While this approach achieves high performance on hardware, it comes at the expense of large memory footprint that prevents parallelization for further scaling of data-rate performance in the range of tens of Gbps required for current and next-generation hyperspectral imaging instrument.
	Moreover, in~\cite{sanchez_2022} two strategies are proposed to remove certain dependencies during the weight update procedure, enabling for 1 sample-per-cycle operation. However, the weight update implementation, which constitutes the critical path, limits the maximum available frequency to 125 MHz.
	
	The request for real-time, high-performing on-board compression motivates our efforts in implementing the CCSDS 123.0-B-2 compression algorithm in rad-hard SRAM FPGAs, while the performance bottleneck caused by the in-loop quantization provides a challenge in achieving high-performance.
	
	In this contribution, we introduce an efficient, scalable and parallel architecture for the hardware implementation of the CCSDS 123.0-B-2 compression algorithm. In order to satisfy the technical requirements of data-rate performance in the range of several Gbps, as expected by several next-generation space missions, the proposed architecture leverages segmentation along the X-axis of the spectral image cube which enables scalable data-rate performance and provides identical compression performance with Y-axis segmentation used in previous approaches. Contrary to Y-axis segmentation, X-axis segmentation requires a constant embedded memory footprint for storing the small three-dimensional neighborhood imposed for the prediction operation. 
	
	Our architecture for the Hyperspectral Compression Engine (HCE), 
	leverages the algorithmic-level optimization described in described in~\cite{MagliTGRS2019}, 
	bypasses the CCSDS 123.0-B-2 internal quantizer data-rate performance bottleneck by employing external, hardware efficient quantization, while operating the Predictor in lossless mode. By employing the previous methods, the compressor design critical path is relocated from the Predictor to a feed-back loop internal to the Hybrid Entropy Coder, where pipeline cannot be applied. We adopt the Hybrid Entropy Coder design~\cite{chatziantoniou_taes_2022}, due to its very-high data-rate performance and its ability to encode low-entropy data, that are present during both lossless and near-lossless compression, thus achieving better compression performance than the other two encoding options, as discussed in CCSDS 120.2-G-2 Informational Report~\cite{ccsds123_green_book}. 
	
	\begin{figure*}[t]
		\centering
		\subfloat[]{
			\includegraphics[width=0.44\linewidth]{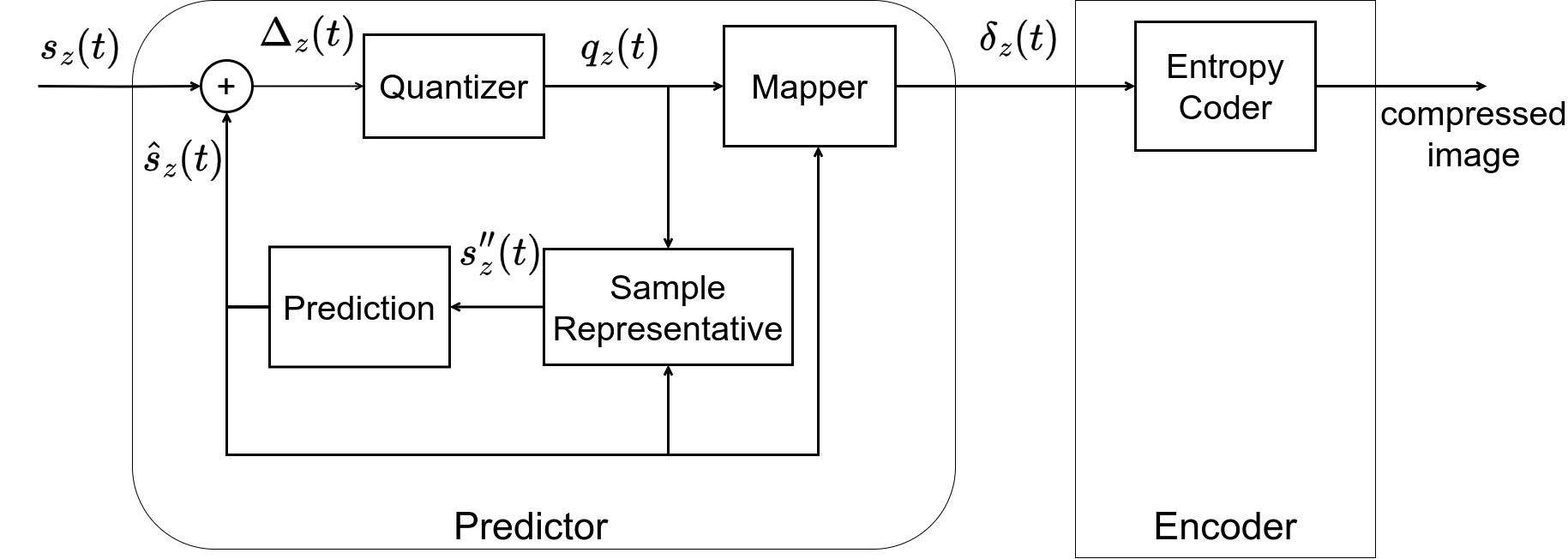}
			\label{fig:compressorschematic}
		}%
		\subfloat[]{
			\includegraphics[width=0.53\linewidth]{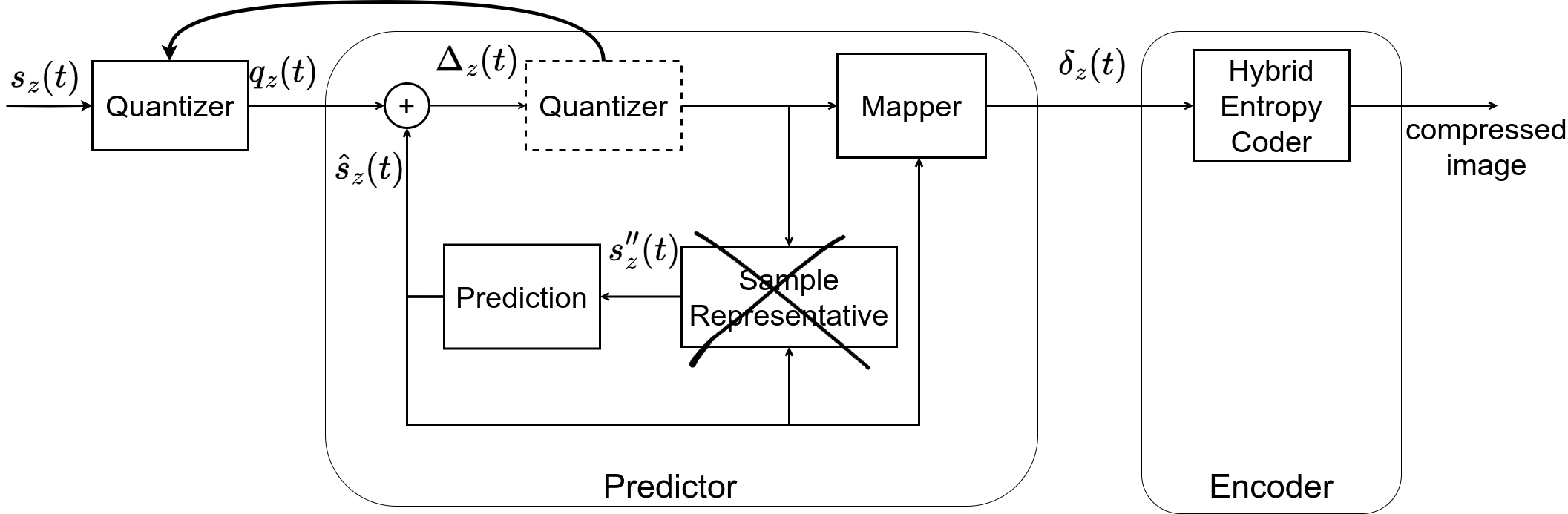}
			\label{fig:ourcompressorschematic}
		}
		\vspace{-1.25mm}
		\caption{Block Diagrams of the CCSDS 123-B-2 compressor. (a) Using in-loop quantizer~\cite{ccsds123_b2_blue_book}, (b) Using external pre-quantization}
		\label{fig:compressor_block_diagrams}
		\vspace{-6.0mm}
	\end{figure*}
	
	An overview of the advanced high data-rate FPGA hardware accelerators for CCSDS algorithms (including forward error correction (FEC) at bit-level and packet-level along with hyperspectral compression) designed in Greece by the Digital Systems and Computer Architecture Laboratory (DSCAL) of the National \& Kapodistrian University of Athens (NKUA) for next generation space data subsystems was outlined in ~\cite{paschalis_VLSI_SoC}. Within the scope of~\cite{paschalis_VLSI_SoC}, a preliminary implementation of the hyperspectral image compression algorithm based on the CCSDS 123.0-B-2 standard was briefly discussed.
	
	Our main contributions introduced in this paper are summarized as follows:
	\begin{enumerate}
		\item[a)] First, for the first-time in open literature, we introduce, in detail, a parallel architecture and implementation of CCSDS 123.0-B-2 leveraging segmentation along the X-axis which enables very high and yet scalable data-rate performance without a prohibiting memory footprint due to parallelization.
		\item[b)] Second, we exploit external quantization to address the Predictor's data-dependencies arising in Band-Interleaved-by-Pixel (BIP) order for near-lossless mode and demonstrate a negligible compression performance penalty.
		\item[c)] Third, since external quantization relocates the critical path to the Hybrid Entropy Coder, we exploit a state-of-the-art data-rate performance Hybrid Entropy Coder~\cite{chatziantoniou_taes_2022} to maximize the whole compressor operating frequency.
	\end{enumerate}
	
	The introduced scalable, parallel architecture has been developed in VHDL, and has been indicatively validated and demonstrated on a commercially available Xilinx KCU105 development board equipped with a Xilinx Kintex Ultrascale XCKU040 SRAM FPGA in -1 speed grade. 
	The architecture has been verified using simulation-based verification at VHDL RTL level, achieving very high code coverage.
	The implementation utilizes advanced SpaceFibre serial link interface IP Cores and testing equipment~\cite{villafrancaSpaceFibreIPCores2022}. Furthermore, the architecture has been validated and demonstrated on an AIRBUS D\&S breadboard featuring an XQRKU060 device as the compression component of the Hi-SIDE H2020 High-Speed Data-Chain project, which was awarded the Innovation in Space Award 2022 at the European Space Forum 2022. Hence, the proposed architecture is easily transferable to Xilinx Radiation-Tolerant Kintex UltraScale XQRKU060 space-grade devices for use in space missions without excluding other space-grade and commercial-of-the-self (COTS) devices.
	
	The Radiation-Tolerant Xilinx Kintex-Ultrascale XQRKU060 FPGA is an indicative example of low-power and radiation hardness technology, delivering outstanding resistance to Single-Event-Upset (SEU), immunity of 80MeV-cm$^2$/mg to Single-Event Latchup (SEL), data path protection from Single-Event Transients (SET), and ability to withstand up to 100 Krad of Total Ionizing Dose (TID). By incorporating these technological benefits, the XQRKU060 FPGA is regarded as an appropriate device for on-board payload data processing applications, such as~\cite{jongelingSwiftApproachFlexible2022}.
	
	The proposed external quantization method offers competitive compression results compared to the standard's internal quantization method for near-lossless compression, while providing high-performance data-rates.
	A single HCE achieves a constant throughput performance of 285 MSamples/s (4.56 Gbps) at 1.68W, while the use of six parallel compression engines, according to the introduced architecture, achieves 1590 MSamples/s (25.44 Gbps) at 6.12W, accurately measured on a full breadboard model based on a commercial Xilinx KCU105 development board. The performance limit is determined by the available FPGA resources and the high-speed serial interface technology. To the best of our knowledge, this accelerator attains the highest data-rate for near-lossless compression functionality utilizing CCSDS 123.0-B-2 algorithm implemented in FPGA technology, targeting space-grade radiation tolerant Kintex UltraScale FPGA technology.
	
	The introduced HCE surpasses the requirements of real-time data processing of current hyperspectral imaging sensors, (e.g the 600 Mbps requirement of the AVIRIS-NG sensor used by NASA's Jet Propulsion Laboratory (JPL)~\cite{aviris-ng}), and is in-line with upcoming and future high data-rate payload instruments for research and commercial space missions. For example, the output data-rate of the HIS (Hyperspectral Imaging Spectrometer), the main instrument on-board the upcoming ESA TRUTHS mission~\cite{TRUTHS2020} is 6.4Gbps, while the NAOMIX push-broom multispectral sensor onboard the Airbus Defence and Space Pléiades Neo constellation generates a output pixel stream at 1.54 Gpix/s of 14 bits each, for a total of roughly 21.1 Gbps~\cite{pleiades_neo}.

	The subsequent sections summarize the organization of this paper: Section 2 provides background information on the CCSDS 123.0-B-2 Recommended Standard and the Hybrid Entropy Coder algorithm. Section 3 describes the introduced architecture. Section 4 presents experimental results, including verification of the introduced architecture, validation of the design on the Xilinx KCU105 development board interfacing with SpaceFibre, along with resource, power and throughput performance statistics of the implemented design. Section 5 surveys related contributions and provides comparisons. Finally, Section 6 concludes the paper.
	
	\section{BACKGROUND}
	The release of the CCSDS 123.0-B-2 standard~\cite{ccsds123_b2_blue_book} provided a low-complexity approach for lossless and near-lossless compression of 3D image data from space-borne imagers. Fig.~\ref{fig:compressorschematic} presents a block diagram of the compression procedures.
	
	The input to the compressor is an image, denoted as $s_z(t)$ where $t=y\cdot N_x+x$, $x=0,...,N_x-1$, $y=0,...,N_y-1$ are the spatial coordinates ($N_x$ columns and $N_y$ rows) and $z=0,...,N_z-1$ the spectral dimension. Multispectral and hyperspectral imagers typically interleave image samples in one of three common orderings: z,y,x (Band SeQuential [BSQ]), y,x,z (Band Interleaved-by-Pixel [BIP]), and y,z,x (Band Interleaved-by-Line [BIL]). In BSQ ordering, samples of each band are accessed in raster-scan order while bands are processed sequentially; in BIP a sample is accessed for all bands before processing next samples in raster-scan order; finally, in BIL each line of samples is accessed for all bands before accessing the next lines.
	
	The Predictor uses a low-complexity adaptive linear prediction method to predict the value of each sample based on the values of a small three-dimensional neighborhood of samples. Prediction is performed causally in a single pass through the image with an adaptively weighted prediction algorithm. As a result of lossy compression, the Predictor performs calculations based on sample representatives $s''_z(t)$ because the original input samples are not available to the decompressor.
	Additionally, in Issue 2, each prediction residual $\Delta_z(t)$, which is the difference between the predicted and actual sample values, is quantized with a uniform quantizer. The quantizer step size can be controlled via an absolute error limit (so that samples can be reconstructed with a user-specified error bound) and/or a relative error limit (so that samples predicted to have smaller magnitude can be reconstructed with lower error). Lossless compression is obtained by setting both the absolute and relative error limits to zero. Finally, the quantized prediction residual $q_z(t)$ is mapped to an unsigned integer mapped quantizer index $\delta_z(t)$, which constitutes the output of the Predictor.
	
	However, since the quantization step is part of the prediction loop, a local decoder is required to reconstruct pixel values in the prediction neighborhood. This introduces strong spectral data dependencies under BIP ordering. It should be noted that under the lossless option, BIP ordering enables deep pipelining and hence allows for high-throughput implementations by exploiting task-level parallelism (multi-threading by switching among bands). This idea was firstly introduced  in~\cite{theodorou_obpdc2016} and further exploited in previous works~\cite{tsigkanos_123b1_obpdc2018, tsigkanos_123b1_2018,tsigkanos_SoC_2020} and other related work~\cite{ santos_hyloc_2016,fjeldtvedt_123b1_2018,santos_shyloc_ieee_taes_2020}. 
	Similarly, spatial data dependencies under BIL and BSQ orderings, affected by the local sum type and prediction mode, impair high-throughput implementations as they are added to the data dependencies of the weight update function. By using the narrow local sums option, introduced in Issue 2, along with the reduced prediction mode, certain spatial data dependencies are eliminated, at the cost of reduced compression performance.	
	In~\cite{sanchez_2022}, two suggested strategies reduce dependencies within the prediction loop by redefining the the weight update calculation with an equivalent expression, effectively eliminating the quantization step from the feedback loop. This modification enables the pipelining of the weight update step, resulting in 1 sample-per-cycle throughput for the BIL order. Nonetheless, the critical path remains sufficiently high, constraining maximum frequency in the range of 125MHz.
	
	\begin{figure*}[t]
		\centering
		\subfloat[]{
			\centering
			\includegraphics[width=0.3\linewidth]{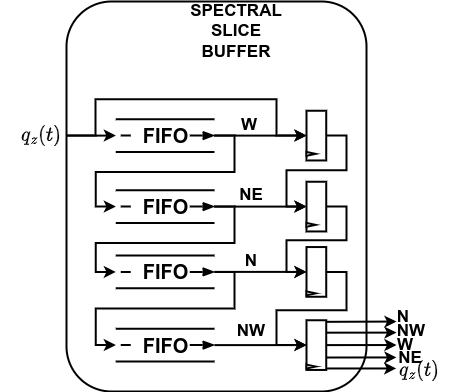}
			\label{fig:predictortop_a}
		}
		\subfloat[]{
			\centering
			\includegraphics[width=0.65\linewidth]{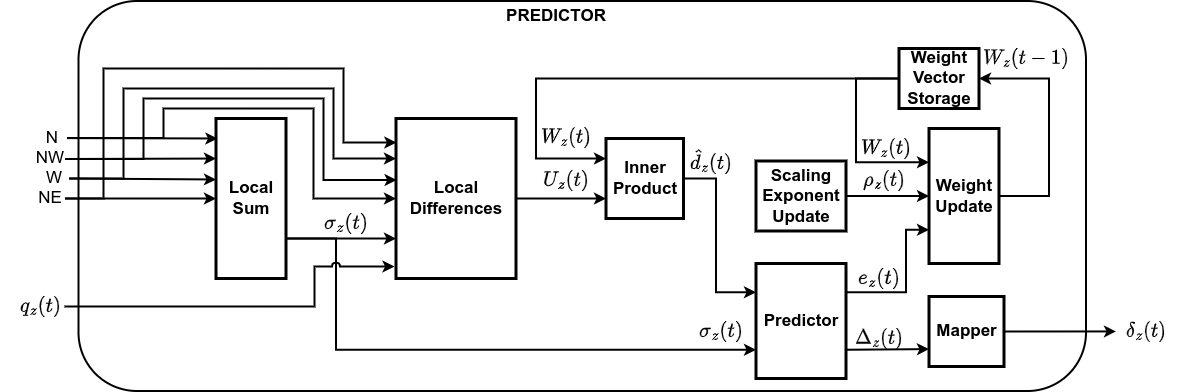}
			\label{fig:predictortop_b}
		}\\
		\subfloat[]{
			\centering
			\includegraphics[width=0.9\linewidth]{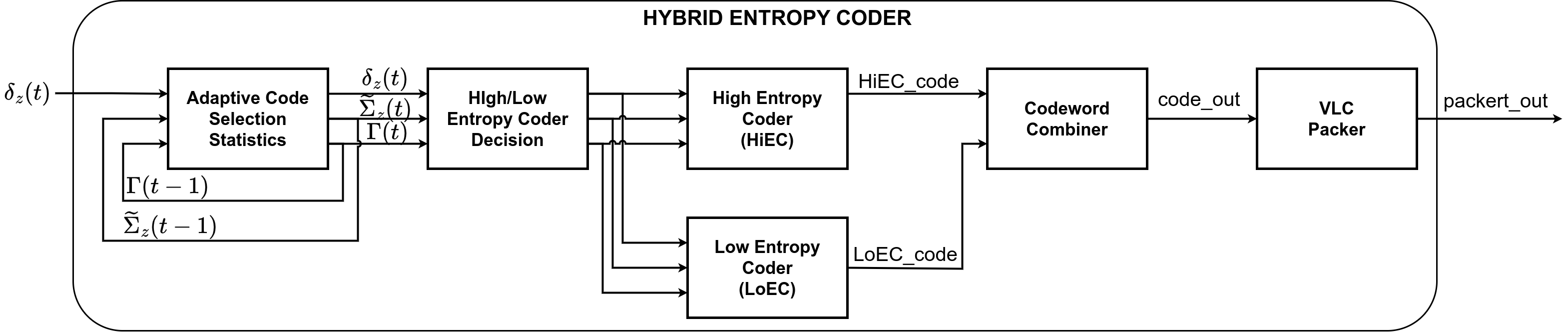}
			\label{fig:hybridtop}
		}
		\vspace{-1.25mm}
		\caption{CCSDS 123.0 Lossless Predictor and Hybrid Entropy Coder top-level block diagrams. (a) Spectral Slice Buffer, (b) Predictor, (c) Hybrid Encoder}
		\label{fig:hceccsds123predictorhybridtop}
		\vspace{-6.0mm}
	\end{figure*}
	
	The Encoder receives the mapped quantizer indices generated by the Predictor and applies encoding using a family of codes. The Standard outlines three possible Encoder options: the Sample Adaptive and the Block-Adaptive from the previous Issue 1, as well as, the new Hybrid Entropy Coder. 
	The Hybrid Entropy Coder is an upgraded version of the entropy coder described in the NASA's Fast Lossless Extended (FLEX) algorithm~\cite{Klimesh_flex_2005,Klimesh_flex_2006,keymeulen_flex_2016}. It reverses the decoding process, resulting in a more efficient memory-use compared to the original FLEX entropy coder, which used interleaved entropy coding.
	The Hybrid Entropy Coder combines the Length-Limited Golomb-Power-of-2 codes of the Sample-Adaptive Entropy Coder with 16 variable-to-variable length "low-entropy" codes that are effective in compressing data with low entropy. The compression becomes more lossy with low-entropy data becoming more frequent, as the quantization error increases. The Hybrid Entropy Coder adapts by switching between high and low entropy encoding on a sample-by-sample basis, using code selection statistics similar to those used by the Sample-Adaptive Entropy Coder. A single output codeword from a low-entropy code may encode multiple samples, allowing for lower compression data-rates than those achieved by the Sample-Adaptive Entropy Coder.
	According to the Informational Report's~\cite{ccsds123_green_book} detailed experimental findings, the Hybrid Entropy Coder, despite being more complex, is intended to achieve better compression performance for low-entropy data in situations where near-lossless compression is employed. Moreover, even if lossless compression is used, it provides improved compression performance compared to other encoders. A comprehensive review of the Issue 2 Standard is presented in~\cite{hernandez-cabronero_ccsds_2021}.
	
	\section{DESIGN ARCHITECTURE}
	
	\subsection{Single Compression Engine with Pre-Quantization}
	The proposed architecture of a single Hyperspectral Compression Engine (HCE) IP Core based on CCSDS 123.0-B-2 standard is shown in (Fig.~\ref{fig:ourcompressorschematic}). The quantization stage performance bottleneck is removed from the prediction loop and an external uniform quantizer is introduced. The quantization step controls the maximum absolute error between the original and reconstructed image samples featuring a \emph{band-dependent} quantization option besides a global quantization step for all bands, enabling users to individually adjust the quantization step of any band in order to distribute the bitrate between spectral bands effectively, according to mission requirements. Quantization step is defined as $Q=2a_z+1$, for absolute error limits $0 \leq a_z \leq 2^{D_A}-1$, for $z=0,\dots,N_z-1$, where $D_{A}$ defines the absolute error limits bit depth. When $a_z$ are equal for all bands, the global absolute error limit constant, $A^*$, $0\leq A^* \leq 2^{D_A}-1$, is used for the calculation of a common quantization step. The proposed external quantizer can be described as 
	\vspace{-2.5mm}
	$$q_z(t) = \Bigg\lfloor\dfrac{s_z(t)}{Q}+\dfrac{1}{2}\Bigg\rfloor$$
	where $s_z(t)$ and $q_z(t)$ are the original and quantized image samples respectively. 
	The hardware friendly implementation of the quantizer uses a 3-stage pipelined DSP48E2 slice performing the $s_z(t)\cdot 1/Q$ multiplication in 16-bit fixed-point arithmetic, where $a_z$ are represented as a 4-bit unsigned integers ($D_A=4$), without compromising the performance. A small internal memory is used to store the $a_z$ values for all bands during HCE configuration.
	The adopted quantization step allows finer selection of compression peak absolute error, in contrast to a more straightforward approach using a power-of-two quantization step, implemented by cutting-off the least significant bits of the image pixels.
	
	\begin{table}[b]
		\vspace{-4.5mm}
		\caption{Supported features of CCSDS 123.0-B-2 -based Compressor IP Core}
		\centering
		\vspace{-1.5mm}
		\begin{tabular}{l l}
			\toprule
			Dynamic range ($D$)  & $2 \leq D \leq 32$ \\
			\multirow{2}{*}{Image Dimensions}   & $2 < N_x,N_y < 4096$ \\
			& $4 < N_z < 512$ \\
			Encoding Order                      & Band Interleaved-by-Pixel (BIP) \\
			Number of Prediction Bands ($P$)    & 3 \\ 
			Prediction Mode                     & Full/Reduced \\
			Local Sum calculation               & Neighbor/Column Oriented \\
			Fidelity Control                    & User-defined absolute error per-band \\
			Entropy Encoder	                    & Hybrid Entropy Coder \\
			\bottomrule
		\end{tabular}
		\label{tab:core_features}
		\vspace{-5.0mm}
	\end{table}
	
	Using pre-quantization, the Predictor operates in lossless mode, exempt from additional spectral data dependencies (across z-axis) in BIP order, which enables deep-pipelining and high-throughput performance. The implementation of the lossless Predictor as in~\cite{tsigkanos_123b1_2018,tsigkanos_SoC_2020}, features full and reduced prediction modes using neighbor and column-oriented local sums for $P=3$ prediction bands. In case that BIL ordering is required, the incoming samples can be reordered internally or externally to the target device, by using a memory buffer of size $N_x\cdot N_z$.
	
	By applying deep-pipeline and taking advantage of the task-level parallelism enabled by the BIP order, the Predictor achieves constant throughput of one sample-per-cycle and very-high data-rate performance. It loosely consists of the \textit{Spectral Slice Buffer} (Fig.~\ref{fig:predictortop_a}) and the \textit{Predictor} (Fig.~\ref{fig:predictortop_b}) units. \emph{Spectral Slice Buffer} is a cascading FIFO scheme used to provide the \emph{Predictor} unit with the neighboring pixels required to initiate the prediction procedure. The \emph{Predictor} unit comprises of several pipelined sub-units each dedicated to a specific function of the prediction algorithm as described by the standard~\cite{ccsds123_b2_blue_book}.
	
	A state-of-the-art \emph{Hybrid Entropy Coder} architecture is used, firstly introduced in~\cite{chatziantoniou_taes_2022}, also operating in BIP order and capable of sample-per-cycle operational throughput and thus able for high data-rate performance. 
	Regardless, \emph{Hybrid Entropy Coder} implementation is updated to provide support for the BIL and BSQ orders without performance loss. The \emph{Hybrid Entropy Coder} architecture consists of several pipelined sub-units as shown in Fig.~\ref{fig:hybridtop}. The image statistics (counter $\Gamma(t)$ and accumulator $\tilde{\Sigma}_z(t)$) are updated in a feedback loop of size $N_z$ in Adaptive Code Selection Statistics unit. Then the high or low entropy encoding option is selected by applying a multiplication scheme, as described in the standard~\cite{ccsds123_b2_blue_book}. The mapped predicted residuals ($\delta_z(t)$) are encoded, either by a Golomb-style codeword generated from the High Entropy Coder (HiEC) unit, or by a codeword selected out of 16 low entropy codetables, from Low Entropy Coder (LoEC) unit. All 16 low entropy codetables are represented as tree-like data-structures stored in memory, while the code selection forms a feedback loop containing the design's critical path. Finally, the produced codewords are packed to 64-bit packets, by a Variable-Length Code (VLC) packer and emitted to the output.
	
	\begin{figure*}[!htb]
		\centering
		\includegraphics[width=0.8\linewidth]{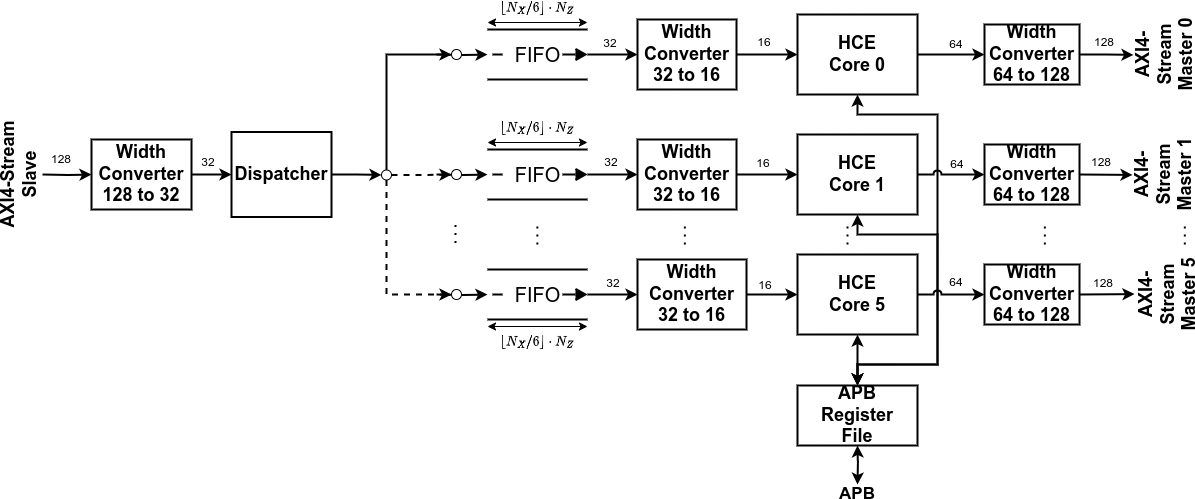}
		\vspace{-1.0mm}
		\caption{Top-level block diagram of the 6-core parallel compressor based on CCSDS 123.0-B-2 hyperspectral and multispectral image compression standard}
		\label{fig:ccsds123b2paralleltop}
	\end{figure*}
	
	The proposed HCE architecture was developed as an IP Core in VHDL, although technology specific blocks (e.g. DSP48E2 slices in Xilinx FPGAs) use technology-specific DSP macro blocks and on-chip Block RAMs. The HCE IP Core interfaces use AXI4-Stream based I/O. Moreover, it is pipelined exploiting a systolic, latency insensitive design pattern, with elastic buffers~\cite{ebs} as pipeline registers. The elastic buffers use AXI4-Stream handshaking and allow for full throughput (1 sample-per-cycle) when neither source or sink are stalling. This design pattern avoids additional controllers for flow control, or superfluous buffering to manage sink side stalls.
	
	The HCE IP Core is configured dynamically by using configuration registers that contain user-selected parameters for the Predictor and Encoder, as well as the quantization steps-per-band (fidelity control), and statically by using several VHDL generics that bound the allowed values of specific parameters. Read-only status registers are used to store operation statistics and debugging information.
	
	The supported features of the CCSDS 123.0-B-2 based Compressor IP Core are shown in Table.~\ref{tab:core_features} which are: i) dynamic range up to 32 bits-per-pixel-per-band (bpppb), ii) up to 4096 rows and columns and up to 512 bands, iii) BIP pixel order, iv) 3 prediction bands, v) full/reduced prediction mode, vi) neighbor/column-oriented local sums and vii) the Hybrid Entropy Coder. 
	
	\begin{figure}[b]
		\centering
		\includegraphics[width=0.9\linewidth]{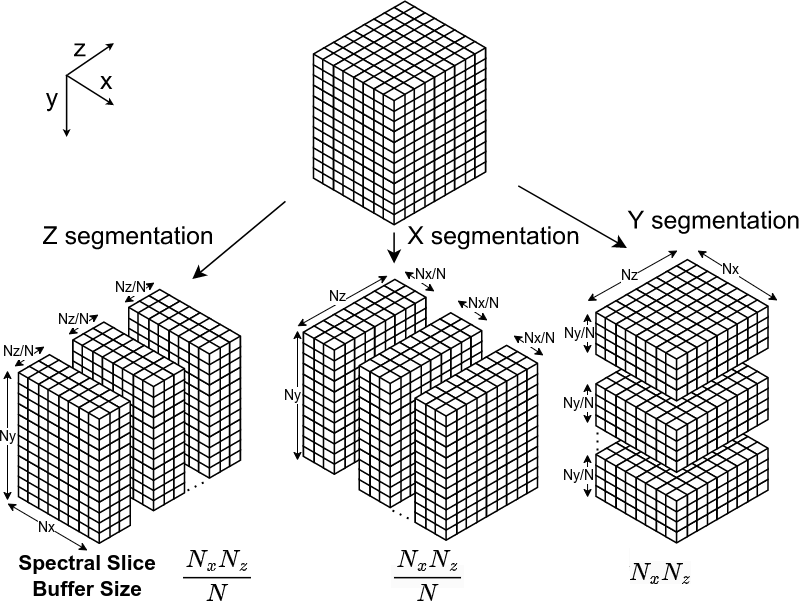}
		\vspace{-1.5mm}
		\caption{Hyperspectral image cube segmentation along X, Y and Z axis with indicated predictor's spectral slice buffer embedded memory requirements}
		\label{fig:cubesegment}
	\end{figure}
	
	\subsection{Parallel Compressor Architecture}
	In order to provide robustness against data corruption along with data-rate performance in the range of several Gbps, as required by next-generation space missions, this scalable parallel architecture, exploits CCSDS 123.0-B-2 segment-level parallelism by partitioning the image along the X-axis of the spectral cube and integrates multiple HCE IP cores.
	The recommended standard~\cite{ccsds123_b2_blue_book} does not directly address image segmentation; however, the working group’s informational report~\cite{ccsds123_green_book} suggests the use of segmentation to improve data-rate performance and robustness to data corruption.
	Partitioning along the X-axis does not affect the embedded memory footprint, since spectral slice buffering required for the predictor to access the small three-dimensional neighborhood, is shared among the different parallel cores, whereas partitioning along the Y-axis would require the same amount of memory for the spectral slice buffer for each segment (Fig.~\ref{fig:cubesegment}). Compression performance for X-axis partitioning is nearly identical and for some images better when compared to Y-axis partitioning~\cite{ccsds123_green_book}, while custom weight initialization does not improve performance for large segments. While Z-axis partitioning provides the same memory requirements as X-axis, it is not considered as a parallelization option by being outperformed by the other partitioning options in terms of compression performance according to~\cite{ccsds123_green_book}.
	
	\begin{table*}[t]
		\centering
		\caption{CCSDS 123.0-B-2 -based Compressor IP Core list of run-time configurable parameters}
		\resizebox{0.9\textwidth}{!}{\begin{tabular}{l l l}
				\toprule
				\textbf{\textsc{Parameter}} & \textbf{\textsc{Definition}} & \textbf{\textsc{Range}} \\
				\midrule
				\multicolumn{3}{c}{\textbf{RUN-TIME PARAMETERS}} \T \\
				\midrule
				\texttt{g\_cores\_num} & Number of parallel cores & $1 \leq$ \texttt{g\_cores\_num} $\leq 6$\\
				\texttt{g\_max\_Nx} & Maximum allowed number of columns & $2 \leq$ \texttt{g\_max\_Nx} $\leq 4096$\\
				\texttt{g\_max\_Ny} & Maximum allowed number of rows & $2 \leq$ \texttt{g\_max\_Ny} $\leq 4096$\\
				\texttt{g\_max\_Nz} & Maximum allowed number of bands & $4 \leq$ \texttt{g\_max\_Nz} $\leq 512$\\
				\texttt{g\_min\_Nz} & Minimum allowed number of bands & $4 \leq$ \texttt{g\_min\_Nz} $\leq 512$\\
				\midrule
				\multicolumn{3}{c}{\textbf{COMPILE-TIME PARAMETERS}} \T \\
				\midrule
				$D$              & Dynamic Range & $2 \leq D \leq \texttt{g\_D\_max}$\\    
				$N_x$            & Number of Columns & $2 \leq N_x \leq$ \texttt{g\_Nx\_max}\\  
				$N_y$            & Number of Rows & $2 \leq N_y \leq$ \texttt{g\_Ny\_max}\\
				$N_z$            & Number of Spectral Bands & \texttt{g\_Nz\_min} $ \leq N_z \leq$ \texttt{g\_Nz\_max}\\
				\midrule
				prediction\_mode  & Prediction Mode & \texttt{prediction\_mode}=\{0: full, 1: reduced\} \\
				local\_sums  	  & Local Sums Type & \texttt{local\_sums}=\{0: neighbor-oriented, 1: column-oriented\}\\
				absolute\_error\_assignment\_flag     & Absolute Error Limit Assignment Method  & \texttt{abs\_err\_flag}=\{0: band-independent, 1:band-dependent\}\\
				$A^*$                     & Absolute Error Limit Constant & $0 \leq $ $A^*$ $\leq 15$ \\
				$\{a_z\}_{z=0}^{N_z-1}$   & Absolute Error Limits per Band  & $0 \leq a_z\leq 15$ \\
				\midrule
				$t_{inc}$        & Weight Update Scaling Exponent Change Interval & $2^4 \leq t_{inc} \leq 2^{11}$\\
				$\nu_{max}$      & Weight Update Scaling Exponent Initial Parameter & $-9 \leq \nu_{min} \leq \nu_{max} \leq 6 $\\
				$\nu_{min}$      & Weight Update Scaling Exponent Final Parameter & $-9 \leq \nu_{min} \leq \nu_{max} \leq 6 $\\
				\midrule
				$U_{max}$        & Unary Length Limit & $8 \leq U_{max} \leq 32$\\
				$\gamma_0$       & Initial Count Exponent & $1 \leq \gamma_0 \leq 8$\\ 
				$\gamma^*$       & Rescaling Counter Size & $min\{4,\gamma_0+1\} \leq \gamma^* \leq 11$\\
				\bottomrule
		\end{tabular}}
		\label{tab:parameters}
		\vspace{-6.0mm}
	\end{table*}
	
	The parallel architecture (Fig.~\ref{fig:ccsds123b2paralleltop}) of the CCSDS 123.0-B-2 -based compressor is using six HCE IP cores, with the upper bound determined by the available device resources and spectral cube dimensions, without loss of generality. Data segmentation and distribution to the cores is handled by a dedicated hardware \textit{Dispatcher}, employing a round-robin scheduling scheme supplying each HCE IP core with an equal image segment from the incoming data stream. In case the number of cores does not equally divide the image dimensions, then the last image segment is padded with the residual column data. In order to maintain one sample-per-cycle throughput, each core is buffered with a queue of size $\lfloor N_x/N \rfloor \cdot N_z$, where $N$ is the number of HCE cores, capable of storing a full segmented line for all spectral bands. In this manner, each HCE IP core consumes data from its dedicated buffer, while the Dispatcher module keeps supplying data to the buffer of the next core, guaranteeing the simultaneous operation of all cores.
	
	The system uses SpaceFibre (ECSS-E-ST-50-11C) interface designed to meet the needs of next-generation institutional missions. SpaceFibre interface is provided by a SpaceFibre Multi-Lane Interface IP Core implemented by STAR-Dundee~\cite{villafrancaSpaceFibreIPCores2022}, communicating with the compressor IP Core through 128-bit AXI4-Stream Interfaces for data transfers and an Advanced Peripheral Bus (APB) interface for Remote Memory Access Protocol (RMAP)~\cite{rmap} target based configuration and control. Moreover, using SpaceFibre for direct configuration and control eliminates the need for an embedded CPU or external memory, simplifying the overall system design and integration.
	
	Data source is provided by a single SpaceFibre Link Virtual Channel (VC), while the compressed data streams by each HCE IP core are using separate VCs sinks. Finally, according to the working group informational report~\cite{ccsds123_green_book}, each image segment is treated as a separate image. Thus, it can be considered as a self-contained downlink packet that can be scheduled for transmission, contributing to the overall system robustness.
	
	\begin{figure*}[p]
		\centering
		\begin{minipage}{0.95\textwidth}
			\centering
			\subfloat{%
				\includegraphics[width=0.88\linewidth]{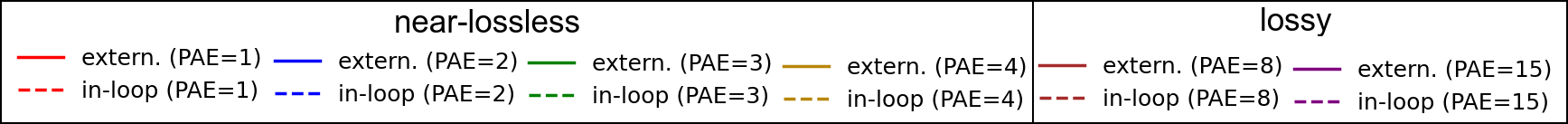}
			}\vspace{+1.5mm}\\
			\setcounter{subfigure}{0}
			\subfloat[]{
				\includegraphics[width=0.26\linewidth]{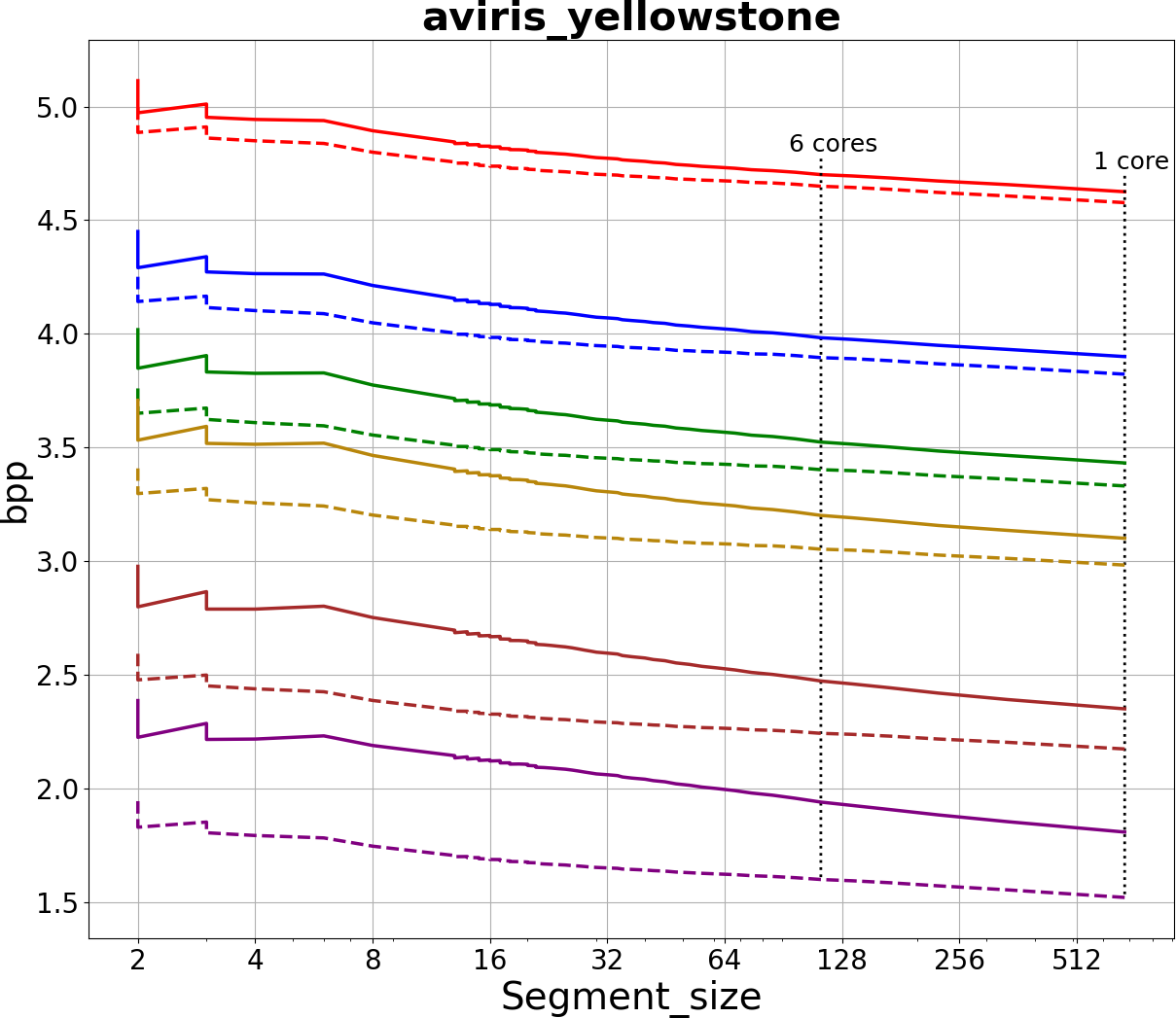}
				\vspace{-1.5mm}
			}
			\subfloat[]{%
				\includegraphics[width=0.26\linewidth]{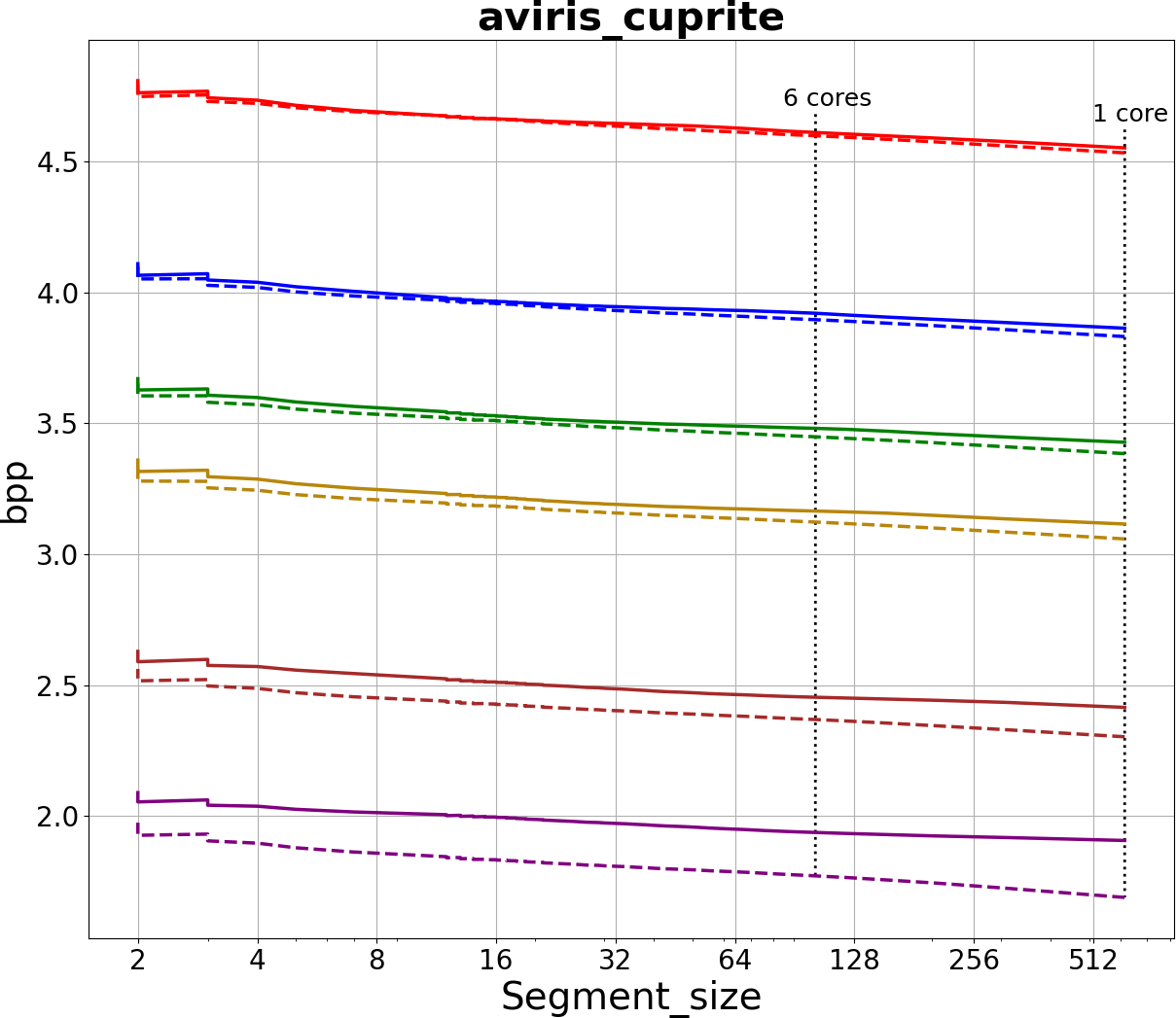}
				\vspace{-1.5mm}
			}
			\subfloat[]{%
				\includegraphics[width=0.26\linewidth]{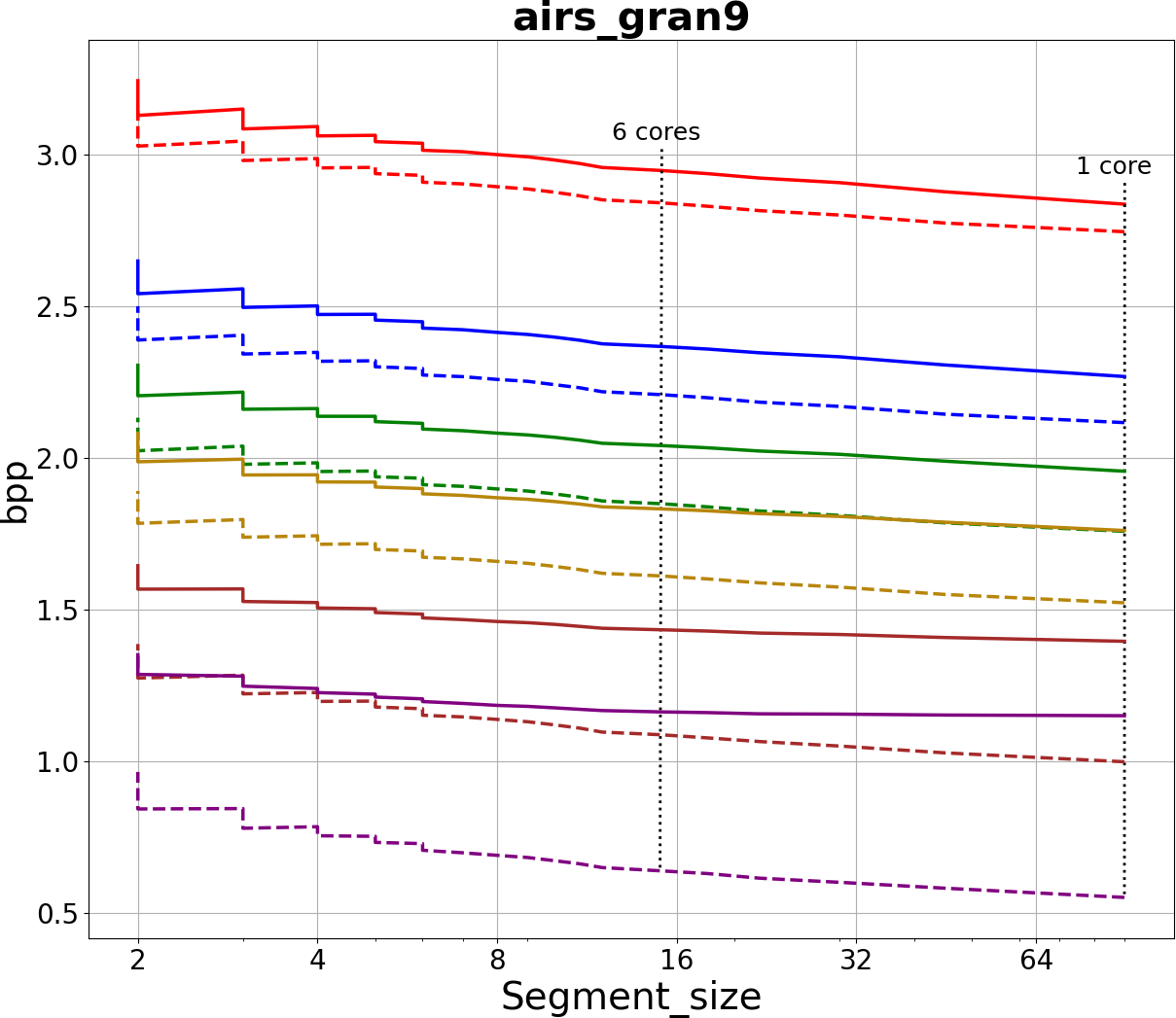}
				\vspace{-1.5mm}
			}\\
			\subfloat[]{%
				\includegraphics[width=0.26\linewidth]{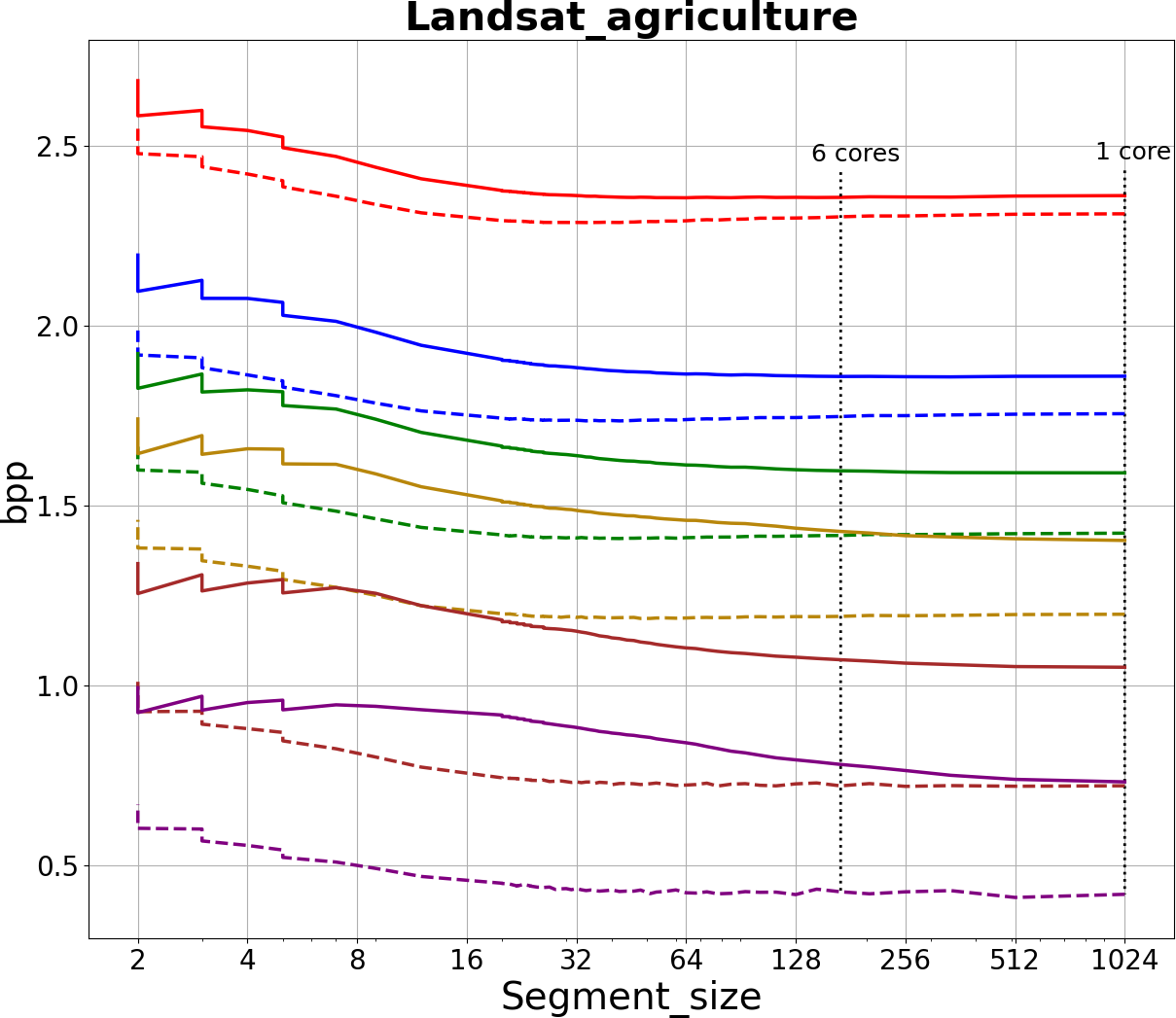}
				\vspace{-1.5mm}
			}
			\subfloat[]{%
				\includegraphics[width=0.26\linewidth]{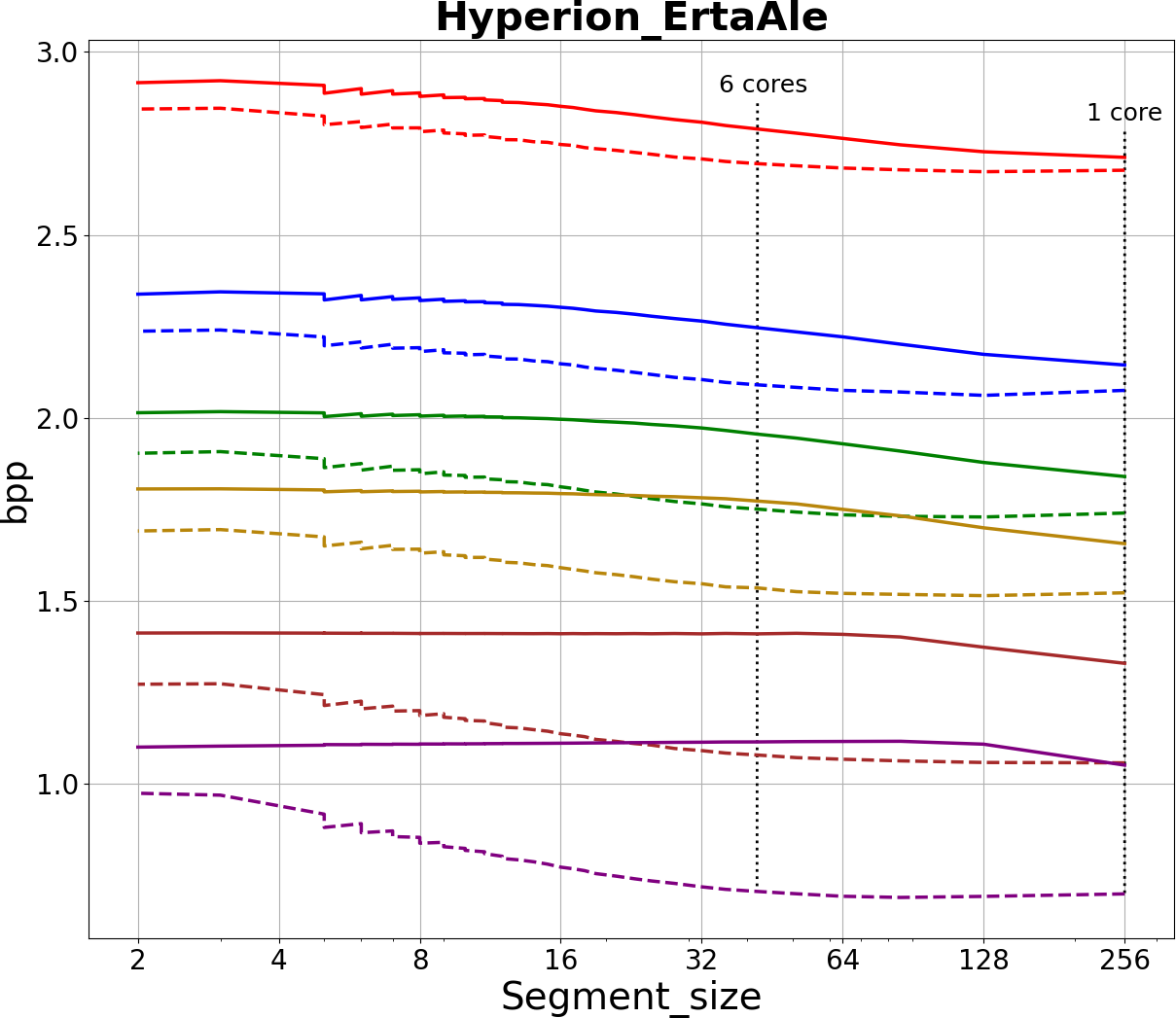}
				\vspace{-1.5mm}
			}
			\subfloat[]{%
				\includegraphics[width=0.26\linewidth]{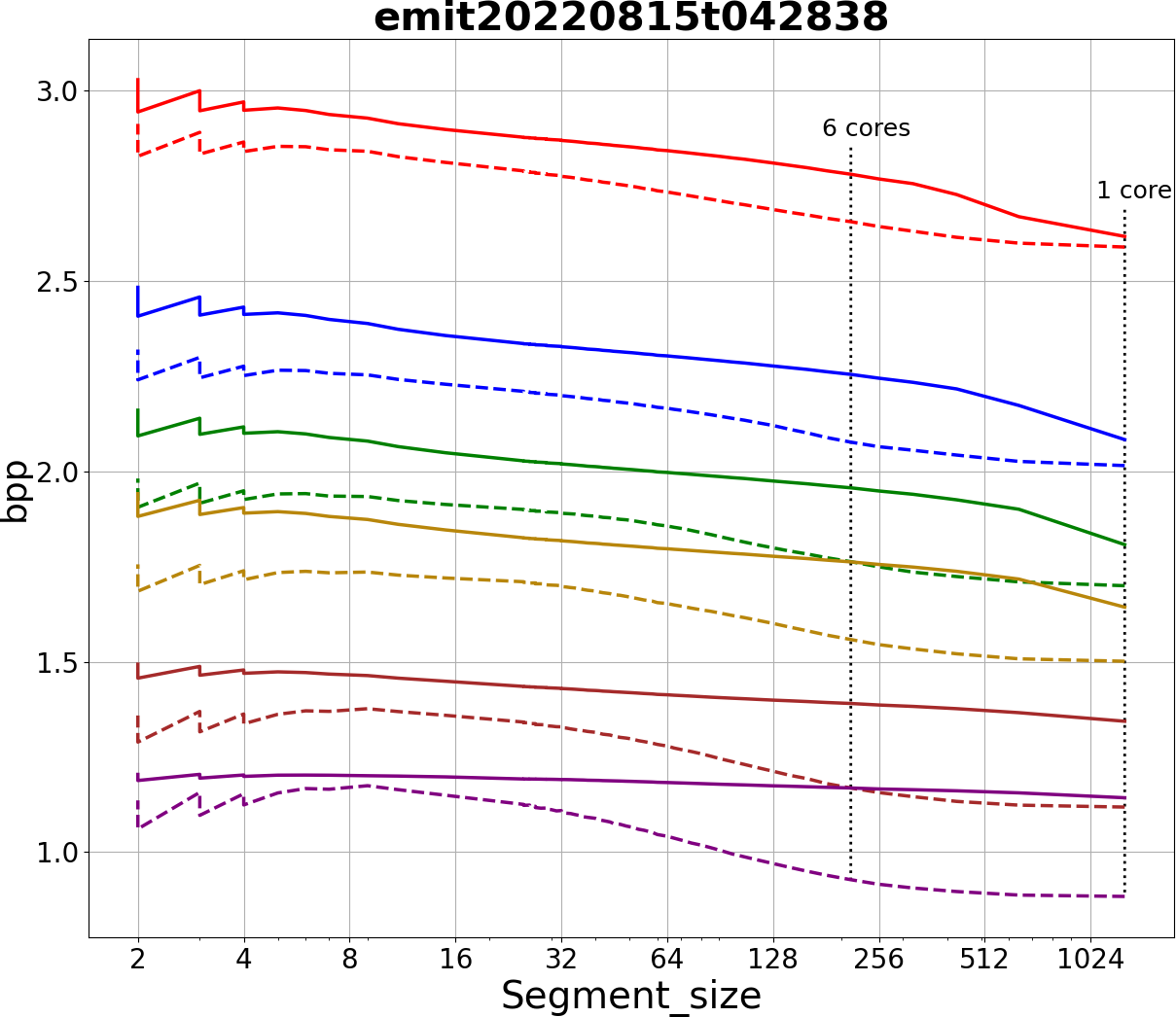}
				\vspace{-1.5mm}
			}
			\vspace{-1.5mm}
			\captionof{figure}{Compression data-rate per segment size between external and internal quantization methods for (a) \emph{aviris\_yellowstone\_sc00}, (b) \emph{aviris\_cuprite\_sc03}, (c) \emph{airs\_gran9}, (d) \emph{Landsat\_agriculture}, (e) \emph{Hyperion\_ErtaAle} and (f) \emph{emit20220815t042838} sensor image scenes, with Peak Absolute Error (PAE) indicating near-lossless (PAE=1,2,3,4) and lossy (PAE=8,15) compression.}
			\label{fig:segmentation_test}
			\vspace{+1.5mm}
		\end{minipage}
		\begin{minipage}{0.95\textwidth}
			\centering
			
			\subfloat{
				\includegraphics[width=0.89\linewidth]{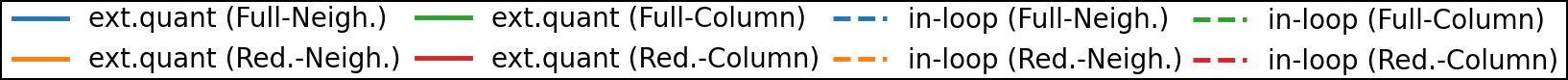}
			}\vspace{+1.5mm}\\
			\setcounter{subfigure}{0}
			\subfloat[]{%
				\includegraphics[width=0.23\linewidth]{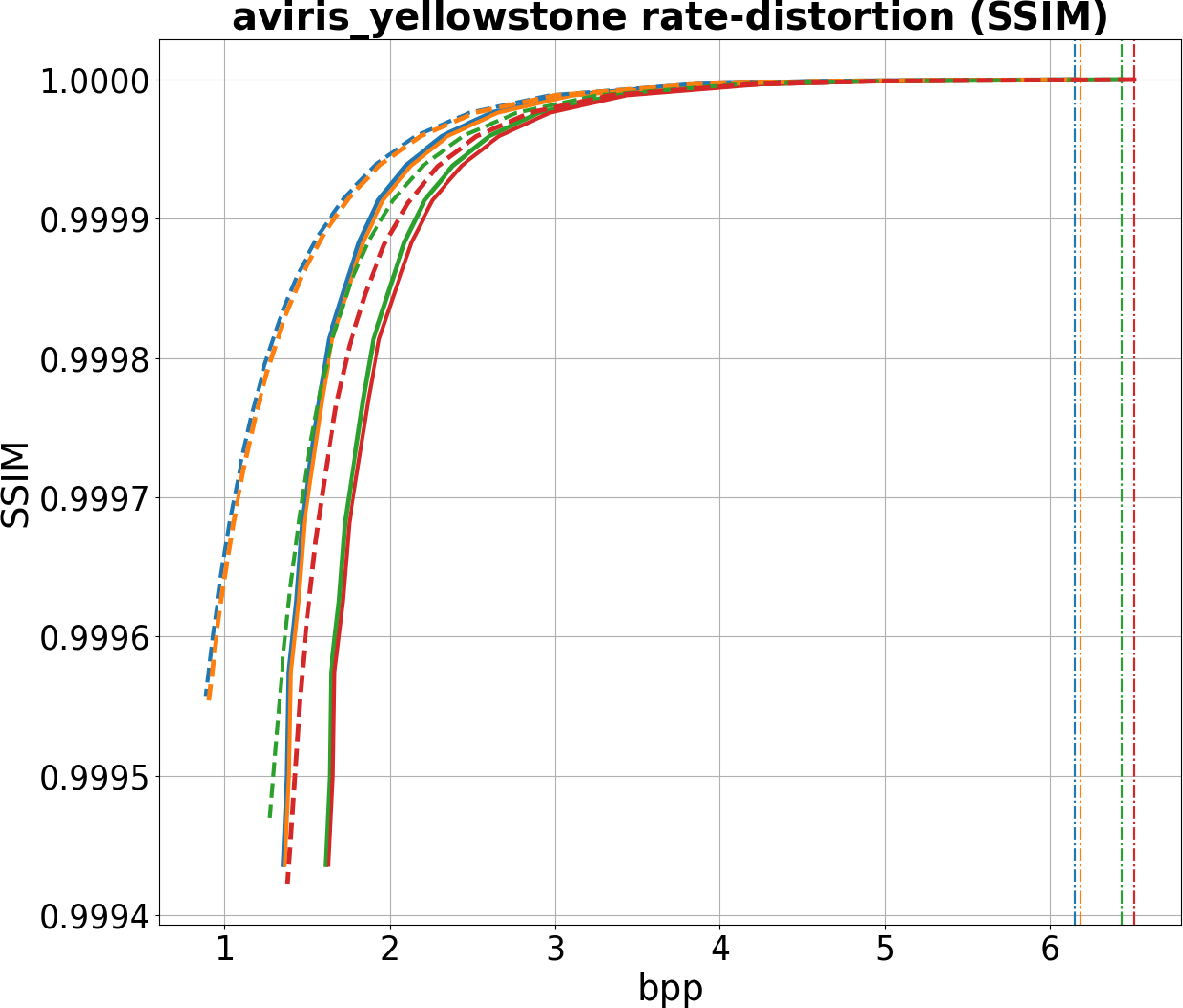}
				\vspace{-3.0mm}
				\includegraphics[width=0.23\linewidth]{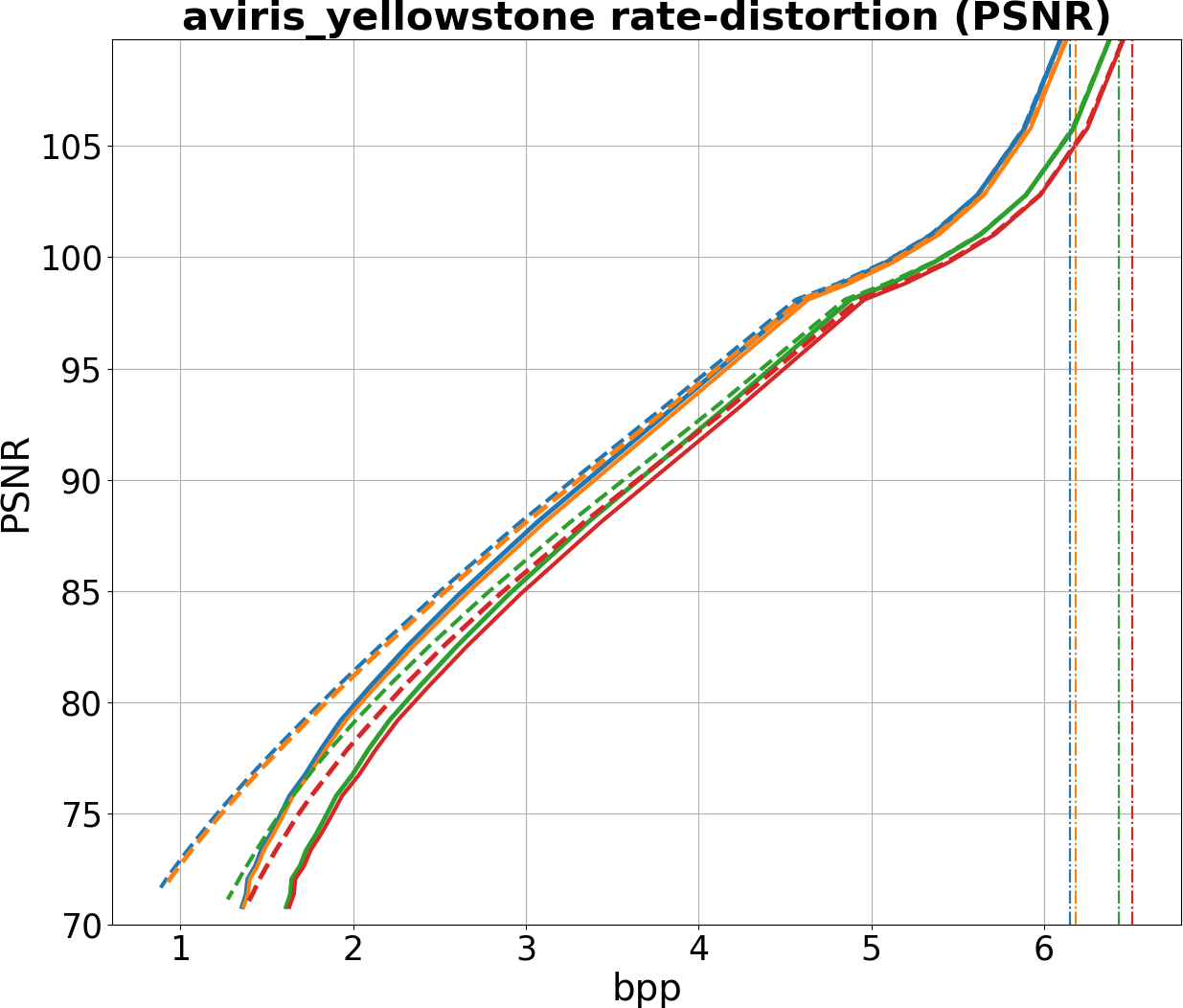}
			}
			\subfloat[]{%
				\includegraphics[width=0.23\linewidth]{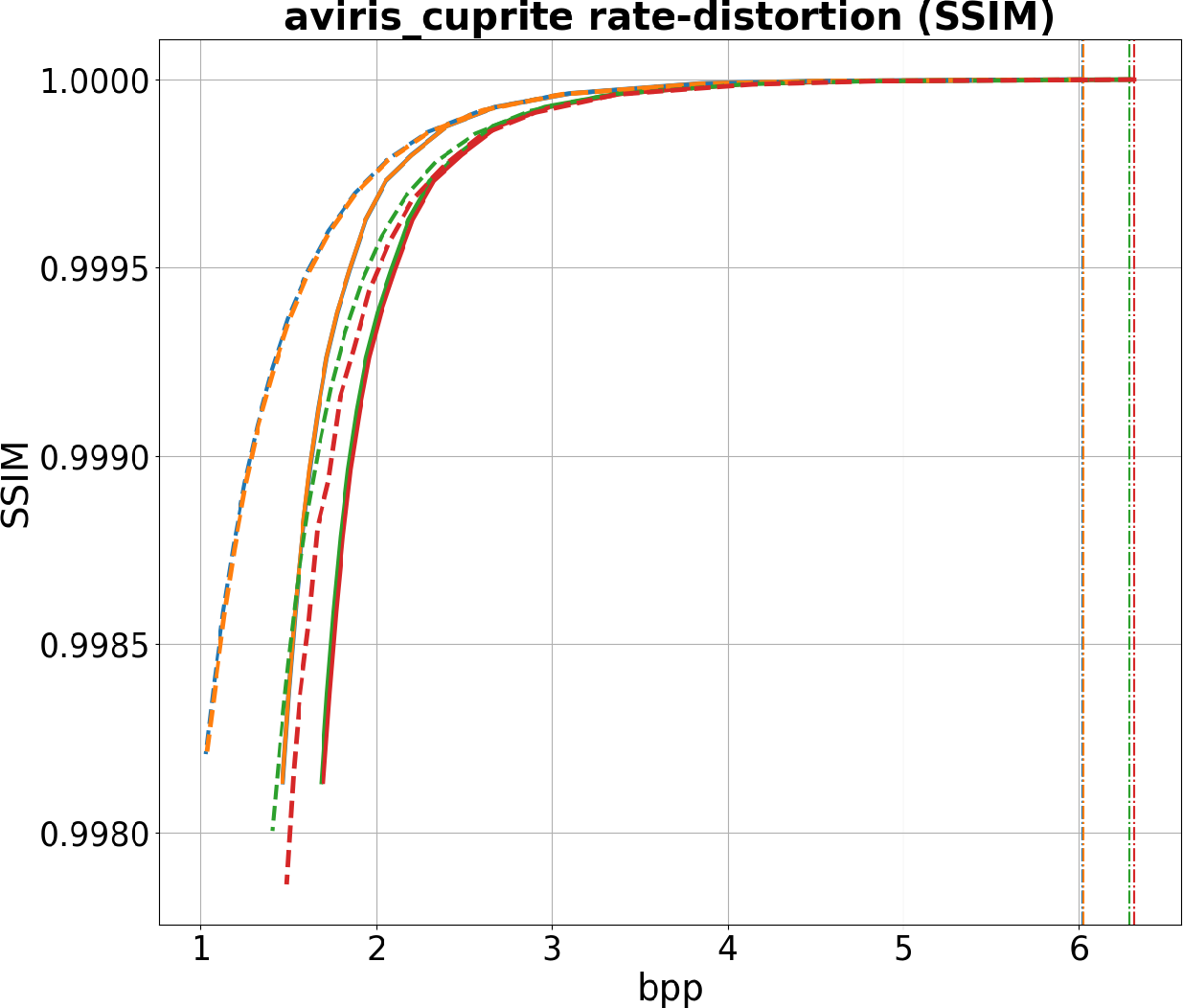}
				\vspace{-3.0mm}
				\includegraphics[width=0.23\linewidth]{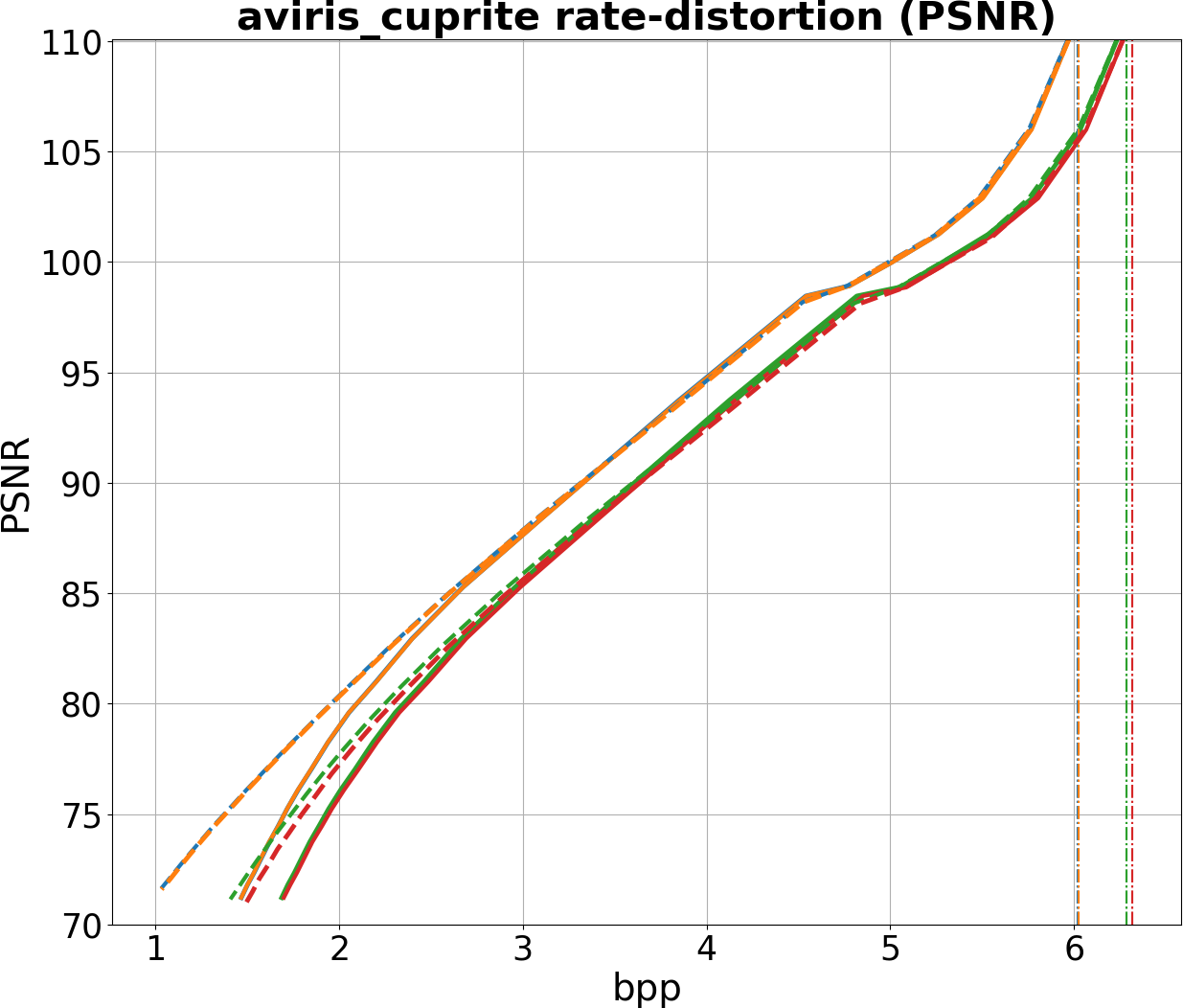}
			}\vspace{-0.5mm}\\
			\subfloat[]{%
				\includegraphics[width=0.23\linewidth]{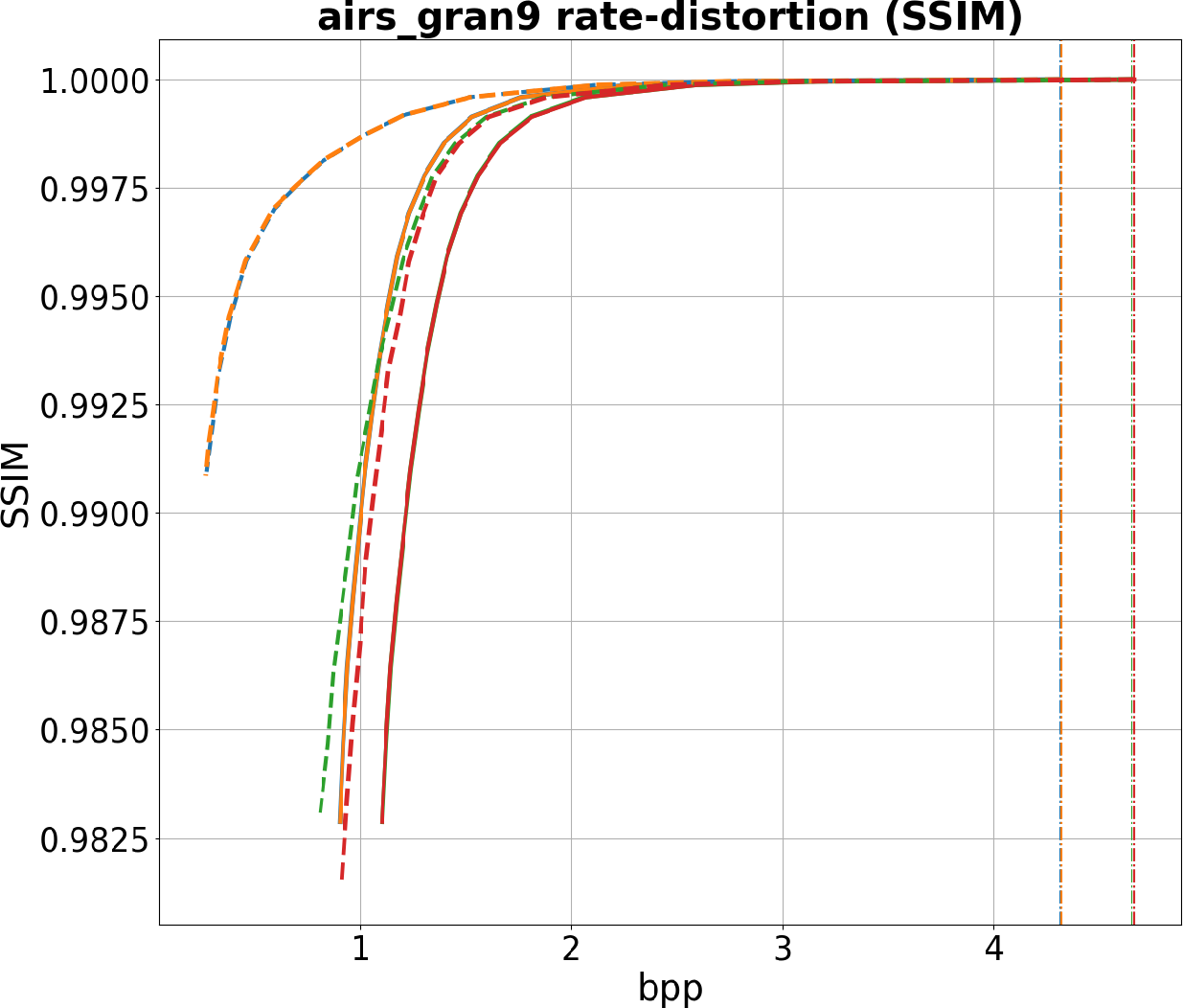}
				\vspace{-3.0mm}
				\includegraphics[width=0.23\linewidth]{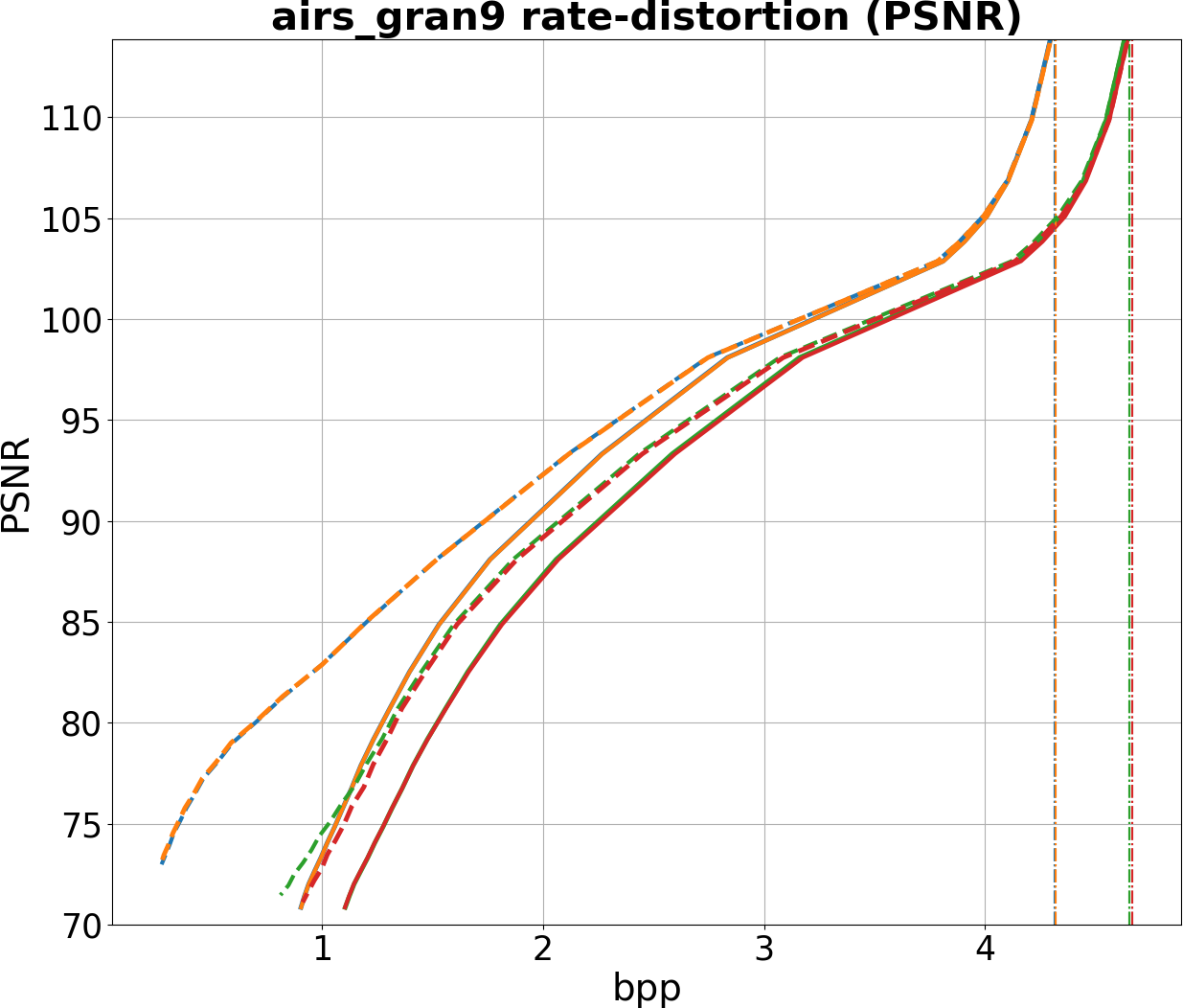}
			}
			\subfloat[]{%
				\includegraphics[width=0.23\linewidth]{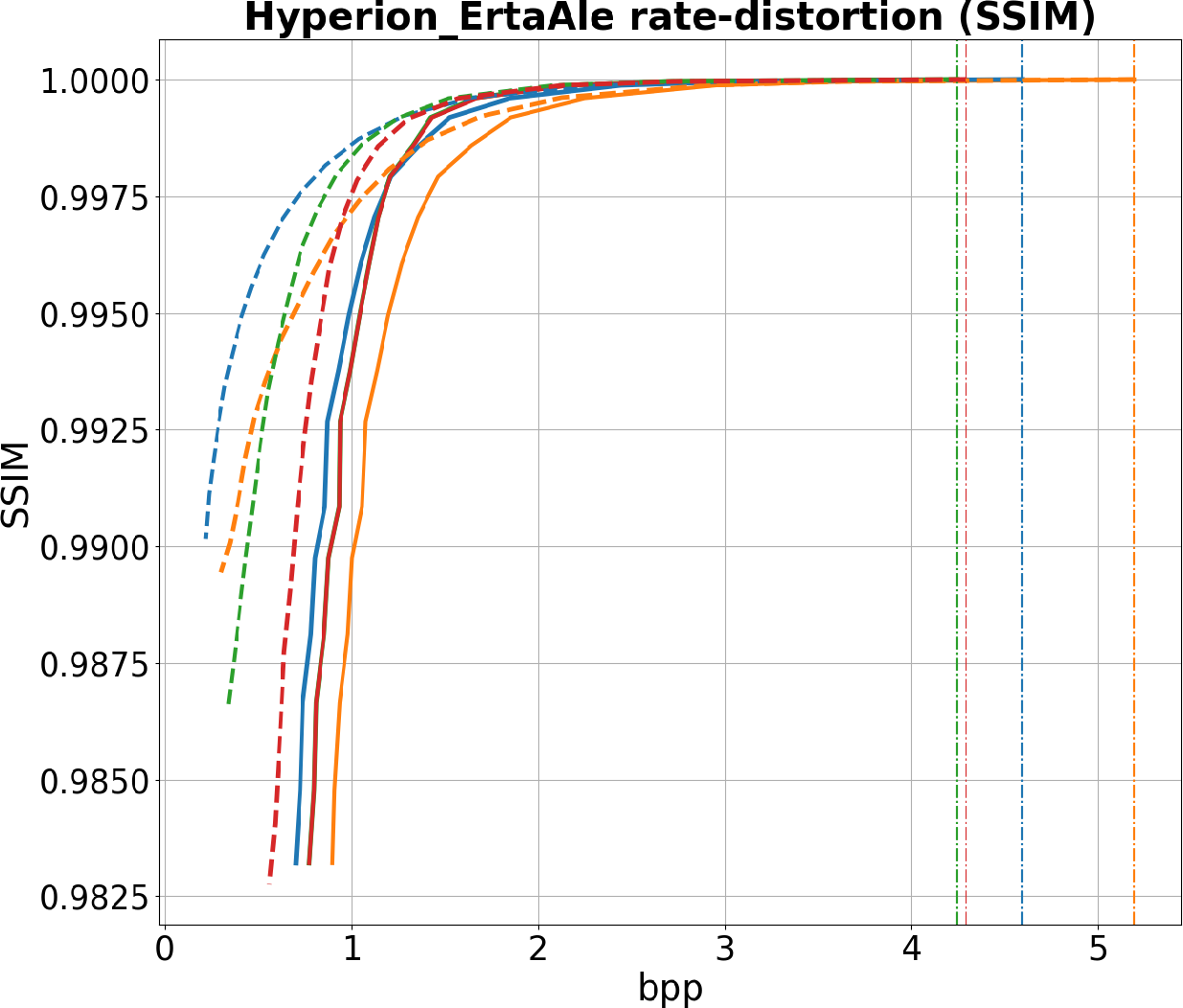}
				\vspace{-3.0mm}
				\includegraphics[width=0.23\linewidth]{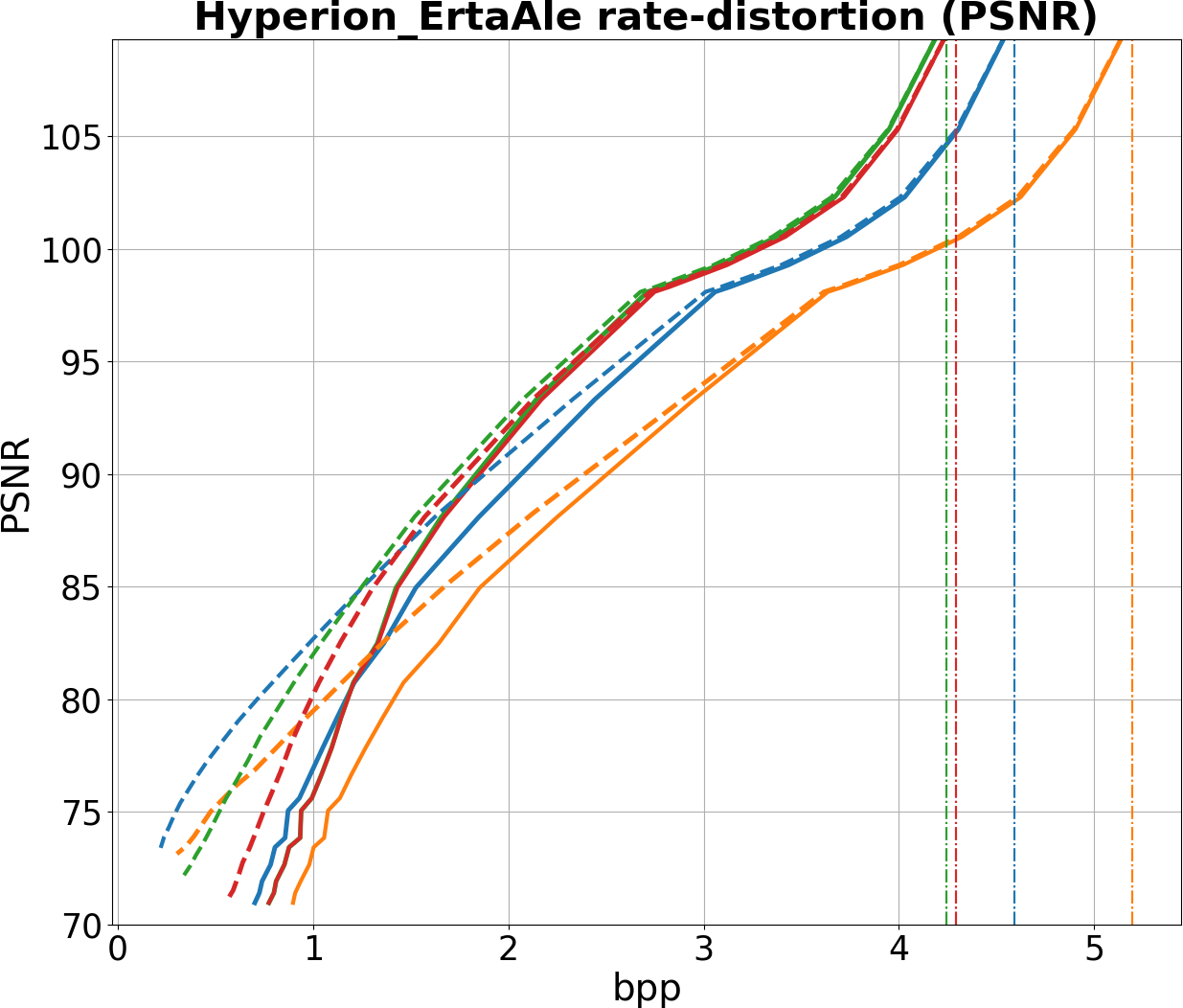}
			}\vspace{-0.5mm}\\
			\subfloat[]{%
				\includegraphics[width=0.23\linewidth]{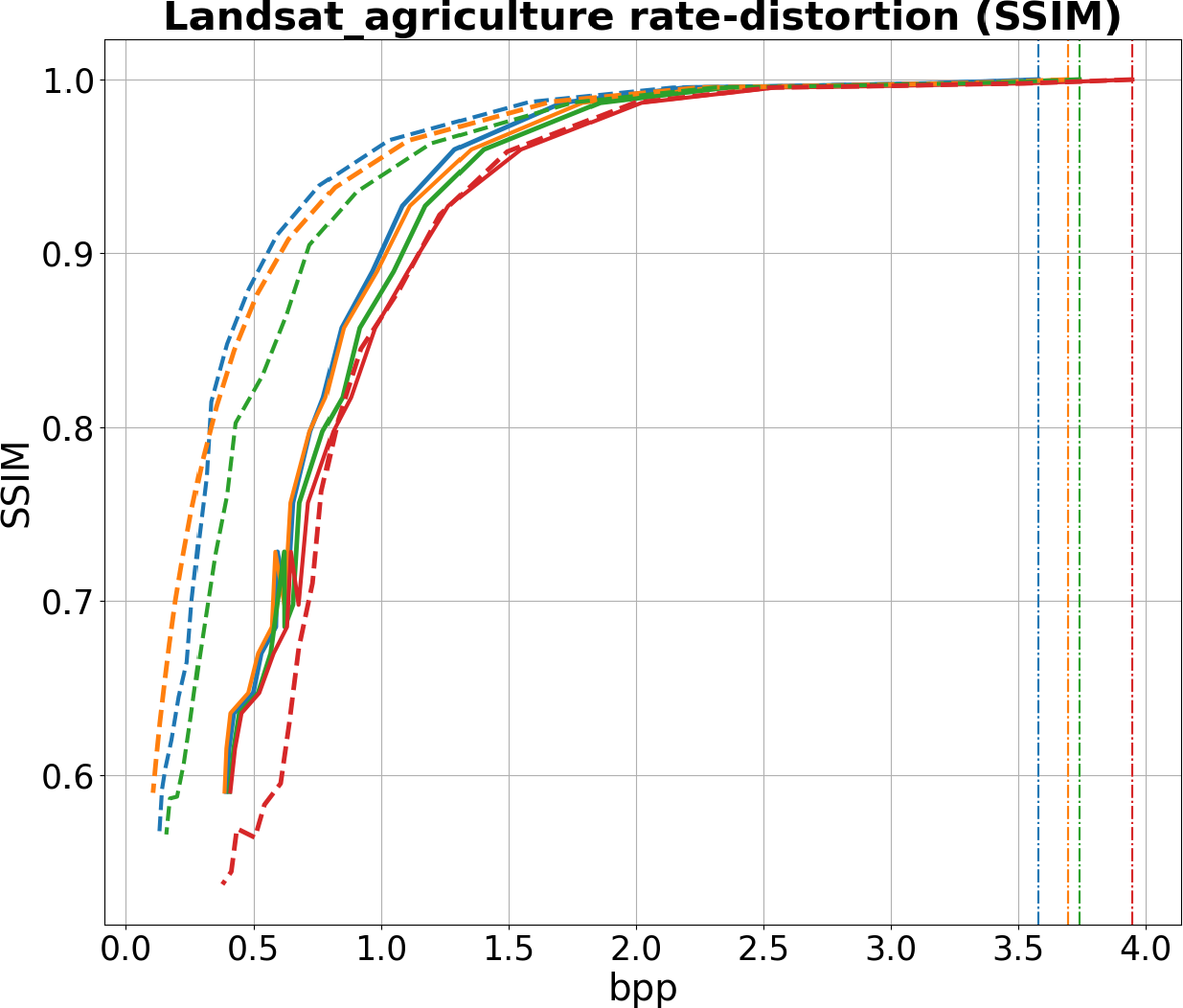}
				\vspace{-3.0mm}
				\includegraphics[width=0.23\linewidth]{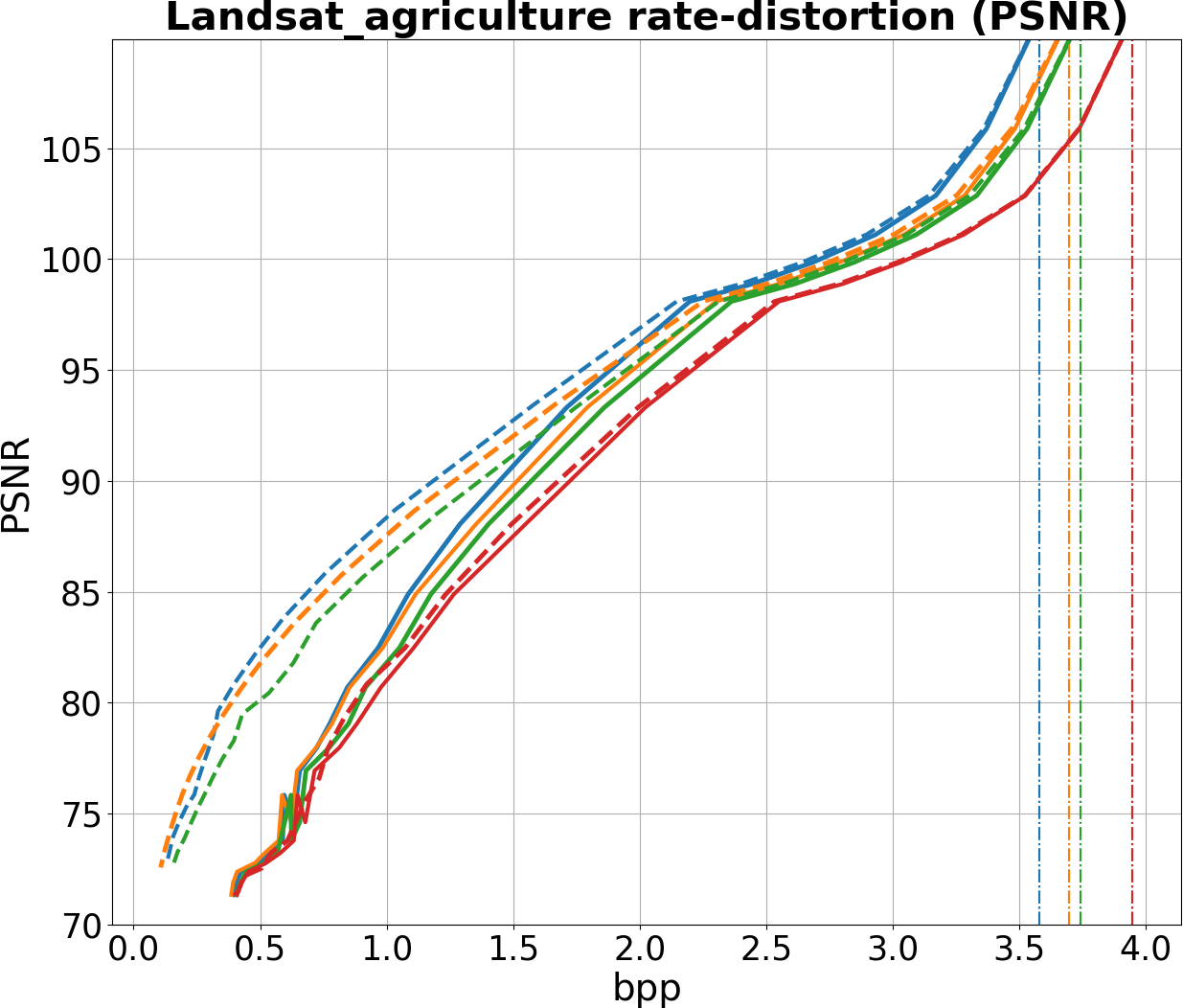}
			}
			\subfloat[]{%
				\includegraphics[width=0.23\linewidth]{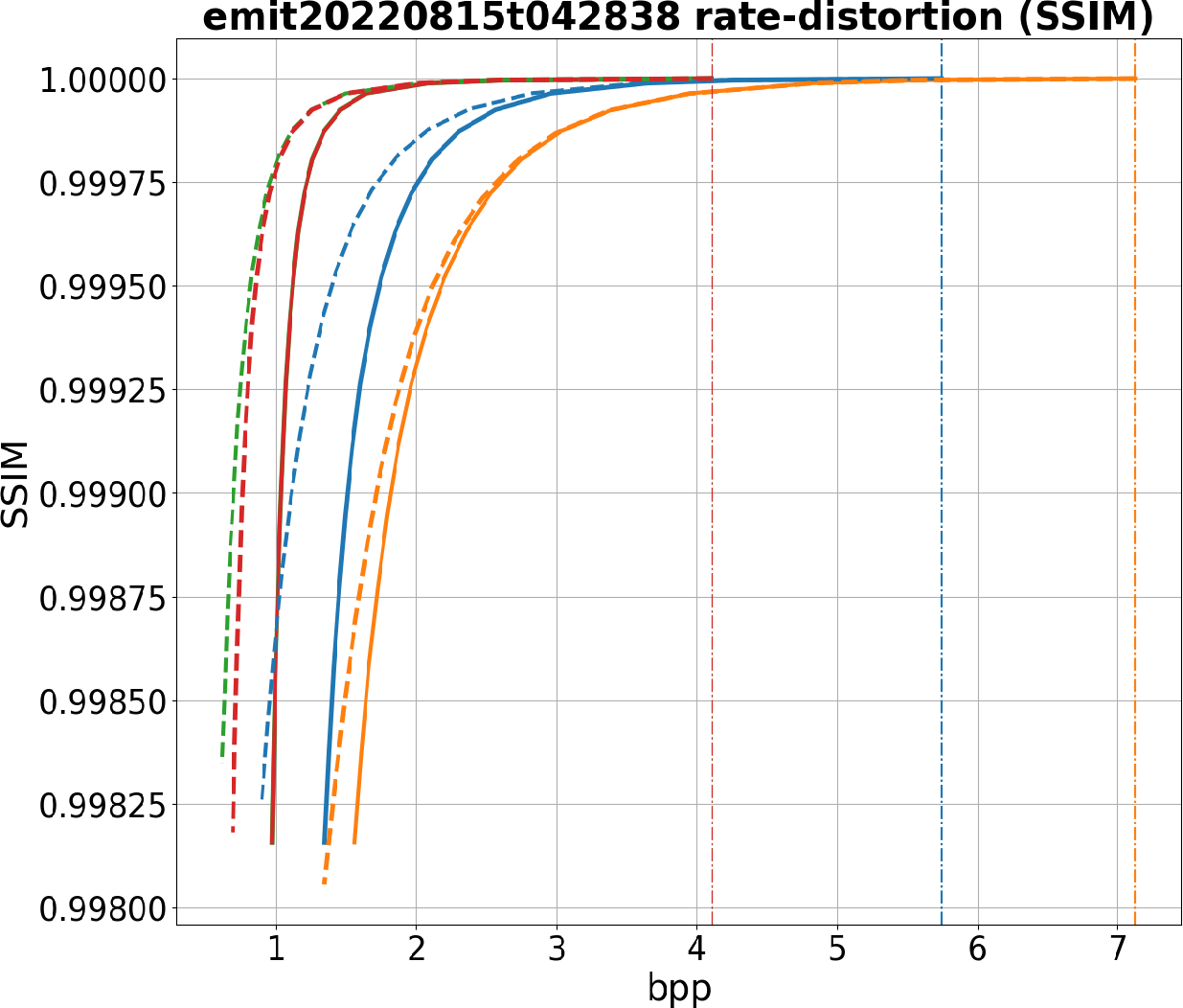}
				\vspace{-3.0mm}
				\includegraphics[width=0.23\linewidth]{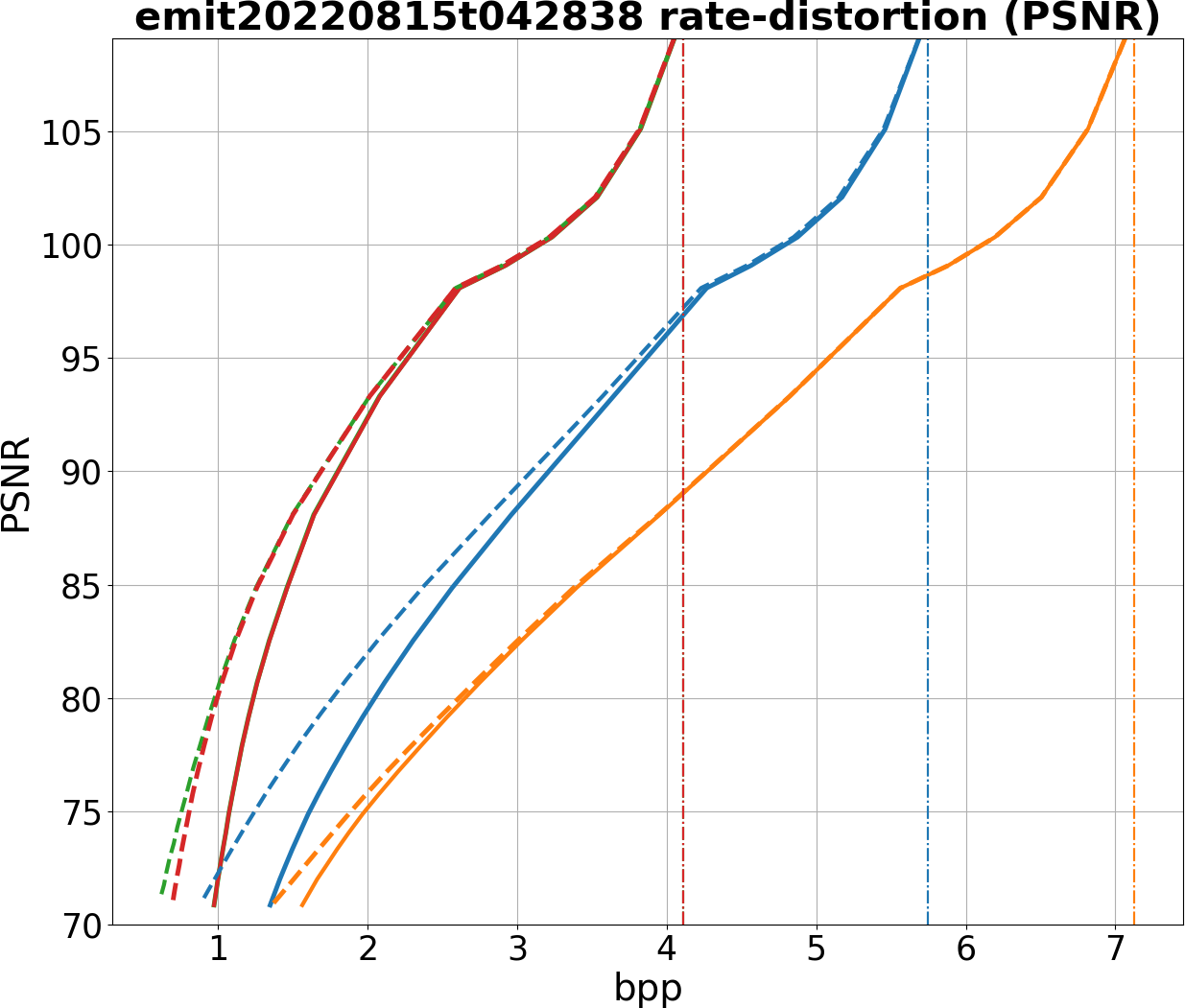}
			}
			\vspace{-1.5mm}
			\caption{Rate-distortion graph displaying quality in PSNR and SSIM over compression data-rate for compression with external per-quantization and internal quantization for full prediction mode with wide neighbor-oriented (\textit{Full-Neigh.}) and column-oriented local sums (\textit{Full-Column}) and reduced prediction mode with neighbor-oriented (\textit{Red.-Neigh.}) and column-oriented (\textit{Red.-Column}) local sums for (a) \emph{aviris\_yellowstone\_sc00}, (b) \emph{aviris\_cuprite\_sc03}, (c) \emph{airs\_gran9}, (d) \emph{Landsat\_agriculture}, (e) \emph{Hyperion\_ErtaAle} and (f) \emph{emit20220815t042838} sensor image scenes. Vertical dashed lines indicate the lossless data-rate point of each prediction mode and local sums pair.}
			\label{fig:rate_dist}
		\end{minipage}
	\end{figure*}
	
	The compressor is configured by user-defined run-time configurable parameters and compile-time VHDL generics. Run-time parameters correspond to CCSDS 123.0-B-2 standard's parameters regarding the image, Predictor and Hybrid Entropy Coder, providing flexibility during in-orbit commissioning phase and instrument calibration. Compile-time generics are used to limit the configurable image dimensions (\texttt{g\_Nx\_max, g\_Ny\_max, g\_Nz\_max, g\_Nz\_min}), dynamic range (\texttt{g\_D\_max}) and the number of cores (\texttt{g\_cores\_num}). Conditional VHDL generics at compile time instantiate the number of HCE Cores instructed by \texttt{g\_cores\_num} along with the number and depth of the FIFO buffers and the Dispatcher's counter limits. A complete list of the supported parameters and their range is shown in Table~\ref{tab:parameters}.

	Configuration registers are used to pass run-time parameters to the HCE IP Core. There are a total of $N_{z\_max}=512$ registers of 4-bits for each $a_z$ and additional 4 resisters of 32-bits for the other run-time compression parameters. To dictate commands for reset, configuration and initiation of compression, there is one 32-bit control register. Each HCE core also maintains 10 32-bit status registers, for compression statistics and debugging information storage. All registers are accessible through a RMAP address space, communicating with the provided APB interface of the SpaceFibre IP Core.
	Configuration and Control registers are shared by all HCE cores, while each HCE core maintains a unique set of Status Registers. An individual register file is kept local to each HCE core for maintaining a local copy of configuration and control registers, as well as, for writing its own Status registers. Glue logic translates the RMAP addresses to local addresses while the user can write configuration and control registers or read the contents of any status register.
	
	\section{EXPERIMENTAL RESULTS}	
	\begin{table*}[hb]
		\centering
		\vspace{-3.5mm}
		\caption{Hyperspectral image scenes used on experiments from various hyperspectral instrument sensors}
		\vspace{-4.5mm}
		\begin{center}
			\resizebox{0.95\textwidth}{!}{
				\begin{tabular}{l|c|c|c|c|c|c}
					\toprule
					& & & & & \multicolumn{2}{c}{\textbf{Optimal}}\\
					\textbf{Image Scene} & \textbf{Nx} & \textbf{Ny} & \textbf{Nz} & \textbf{Dyn. range}\B  & \textbf{Prediction Mode} & \textbf{Local Sum Type}  \\
					\hline \T
					\emph{aviris\_yellowstone\_sc00} & 680 & 512 & 224 & 16 & full & wide, neighbor\\
					\emph{aviris\_cuprite\_sc03} & 614 & 512 & 224 & 16 & full & wide, neighbor\\
					\emph{airs\_gran9} & 90 & 135 & 1501 & 14 & reduced & wide, neighbor\\
					\emph{Landsat\_agriculture} & 1024 & 1024 & 6 & 8 & full & wide, neighbor\\
					\emph{Hyperion\_ErtaAle-EO1H1680502010057110KF-level0} & 256 & 3187 & 242 & 12 & full & wide, column\\
					\emph{emit20220815t042838\_o22703\_s000\_l1a\_raw\_b0106\_v01} & 1280 & 1280 & 237 & 14 & reduced & wide, column\\
					\bottomrule 
			\end{tabular}}
		\end{center}
		\label{tab:test_images}
	\end{table*}
	
	\begin{table*}
		\caption{Summary statistics tables regarding the image quality between external and internal quantization methods: (a) Maximum/minimum and average absolute difference of PSNR between external and internal quantization methods for all graphs on Fig.~\ref{fig:rate_dist}, (b) PSNR, SSIM and bpp values for PAE=1,2 (close to instrument's sensor noise level) between external and internal quantization methods. }
		\vspace{-1.5mm}
		\subfloat[]{
			\centering
			\resizebox{0.57\textwidth}{0.17\textheight}{
				\begin{tabular}{l|c|c|c|c}
					\toprule
					\textbf{ABS. PSNR} & \multirow{2}{*}{\textbf{full+neighbor}} & \multirow{2}{*}{\textbf{full+column}} & \multirow{2}{*}{\textbf{reduced+neighbor}} & \multirow{2}{*}{\textbf{reduced+column}} \B \\
					\textbf{DIFF. (dB)} &  &  &  &  \B \\
					\hline 
					\multicolumn{5}{c}{\textbf{\textit{AVIRIS\_yellowstone\_sc00}}} \T \\
					\hline 
					\textit{\textit{MAX}}  	  & \textbf{3.714} & 3.173 & 3.692 & 2.437 \T \\
					\textit{\textit{MIN}}  	  & \textbf{0.216} & 0.307 & 0.266 & 0.311 \\
					\textit{\textit{AVERAGE}} & \textbf{1.238} & 1.271 & 1.293 & 1.064 \\
					\hline
					
					\multicolumn{5}{c}{\textbf{\textit{AVIRIS\_cuprite\_sc03}}} \T \\
					\hline \T
					\textit{MAX}  	 & \textbf{4.354} & 2.871 & 4.296 & 2.392 \\
					\textit{MIN}  	 & \textbf{0.009} & 0.110 & 0.007 & 0.095 \\
					\textit{AVERAGE} & \textbf{1.053} & 0.841 & 1.028 & 0.728 \\
					\hline
					
					\multicolumn{5}{c}{\textbf{\textit{AIRS\_gran9}}} \T \\
					\hline \T
					\textit{MAX}  	 & 5.920 & 4.529 & \textbf{5.948} & 3.997 \\
					\textit{MIN}  	 & 0.216 & 0.135 & \textbf{0.217} & 0.095 \\
					\textit{AVERAGE} & 1.709 & 1.673 & \textbf{1.716} & 1.585 \\
					\hline
					
					\multicolumn{5}{c}{\textbf{\textit{Landsat\_agriculture}}} \T \\
					\hline \T
					\textit{MAX}      & \textbf{3.132} & 3.034 & 3.177 & 0.615 \\
					\textit{MIN}      & \textbf{0.094} & 0.152 & 0.151 & 0.019 \\
					\textit{AVERAGE}  & \textbf{0.882} & 0.934 & 0.980 & 0.260 \\
					\hline
					
					\multicolumn{5}{c}{\textbf{\textit{Hyperion\_ErtaAle-EO1H1680502010057110KF-level0}}} \T \\
					\hline \T
					\textit{MAX}  	 & 3.749 & \textbf{3.631} & 4.081 & 2.801 \\
					\textit{MIN} 	 & 0.047 & \textbf{0.074} & 0.058 & 0.066 \\
					\textit{AVERAGE} & 1.161 & \textbf{0.883} & 1.158 & 0.657 \\
					\hline
					
					\multicolumn{5}{c}{\textbf{\textit{emit20220815t042838\_o22703\_s000\_l1a\_raw\_b0106\_v01}}} \T \\
					\hline \T
					\textit{MAX} 	 & 4.201 & 4.411 & 1.059 & \textbf{4.348} \\
					\textit{MIN} 	 & 0.100 & 0.043 & 0.014 & \textbf{0.042} \\
					\textit{AVERAGE} & 1.661 & 1.002 & 0.346 & \textbf{0.923} \\
					\bottomrule
			\end{tabular}}
			\label{tab:rate_dist_table}
		}
		\hspace{1.5mm}%
		\subfloat[]{
			\centering
			\resizebox{0.36\textwidth}{0.175\textheight}{
				\begin{tabular}{c|l|c|c|c}
					\toprule\
					\textbf{PAE} & \textbf{Method} & \textbf{PSNR} & \textbf{SSIM}  & \textbf{bpp$^*$}\\
					\hline
					\multicolumn{5}{c}{\textbf{\textit{AVIRIS\_yellowstone\_sc00}} \textbf{[lossless bpp: 6.15]}} \T\\
					\hline \T
					\multirow{2}{*}{1}  & ext. quant & 98.090 & 0.9999989 & 4.56\\
					& in-loop    & 98.090 & 0.9999989 & 3.81\\ 
					\hline \T
					\multirow{2}{*}{2}  & ext. quant & 93.319 & 0.9999966 & 4.59\\
					& in-loop    & 93.319 & 0.9999966 & 3.86\\
					\hline				
					
					\multicolumn{5}{c}{\textbf{\textit{AVIRIS\_cuprite\_sc03}} \textbf{[lossless bpp: 6.02]}} \T\\
					\hline \T
					\multirow{2}{*}{1}  & ext. quant & 98.455 & 0.9999964 & 4.54\\
					& in-loop    & 98.185 & 0.9999960 & 4.52\\ 
					\hline \T
					\multirow{2}{*}{2}  & ext. quant & 93.751 & 0.9999897 & 3.85\\
					& in-loop    & 93.419 & 0.9999882 & 3.82\\
					\hline
					
					\multicolumn{5}{c}{\textbf{\textit{AIRS\_gran9}} \textbf{[lossless bpp: 4.32]}} \T\\
					\hline \T
					\multirow{2}{*}{1}  & ext. quant & 98.090 & 0.9999588 & 2.84\\
					& in-loop    & 98.091 & 0.9999588 & 2.27\\ 
					\hline \T
					\multirow{2}{*}{2}  & ext. quant & 93.321 & 0.9998764 & 2.75\\
					& in-loop    & 93.321 & 0.9998764 & 2.12\\
					\hline
					
					\multicolumn{5}{c}{\textbf{\textit{Landsat\_agriculture}} \textbf{[lossless bpp: 3.58]}} \T\\
					\hline \T
					\multirow{2}{*}{1} & ext. quant & 98.093 & 0.9954173 & 2.20\\
					& in-loop    & 98.095 & 0.9954193 & 2.15\\
					\hline \T
					\multirow{2}{*}{2} & ext. quant & 93.316 & 0.9865997 & 1.71\\
					& in-loop    & 93.450 & 0.9870782 & 1.58\\
					\hline	
					
					\multicolumn{5}{c}{\textbf{\textit{Hyperion\_ErtaAle-EO1H1680502010057110KF-level0}}} \T \\
					\multicolumn{5}{c}{\textbf{[lossless bpp: 4.24]}} \\
					\hline \T
					\multirow{2}{*}{1} & ext. quant & 98.091 & 0.9999592 & 2.71\\
					& in-loop    & 98.092 & 0.9999592 & 2.14\\
					\hline \T
					\multirow{2}{*}{2} & ext. quant & 93.318 & 0.9998778 & 2.68\\
					& in-loop    & 93.351 & 0.9998786 & 2.07\\
					\hline
					
					\multicolumn{5}{c}{\textbf{\textit{emit20220815t042838\_o22703\_s000\_l1a\_raw\_b0106\_v01}}} \T \\
					\multicolumn{5}{c}{\textbf{[lossless bpp: 4.11]}} \\
					\hline \T
					\multirow{2}{*}{1} & ext. quant & 98.091 & 0.9999964 & 2.62\\
					& in-loop    & 98.090 & 0.9999964 & 2.08\\
					\hline \T
					\multirow{2}{*}{2} & ext. quant & 93.319 & 0.9999891 & 2.59\\
					& in-loop    & 93.324 & 0.9999891 & 2.01\\
					\bottomrule 
					\multicolumn{5}{l}{$^*$for optimal prediction mode, local sums type combination} \T
			\end{tabular}}
			\label{tab:pae1_2_psnr_ssim}
		}
		\label{tab:summary_tabs}
	\end{table*}

	\subsection{Rate-distortion performance evaluation}	
	In this paper, we expand the algorithmic-level compression performance findings presented in~\cite{MagliTGRS2019}, by conducting a series of experiments on hyperspectral image scenes sourced from different instrument sensors, acquired from the CCSDS Test Image Corpus (Table~\ref{tab:test_images}), in order to validate the compression performance of the pre-quantization method in contrast to the CCSDS 123.0-B-2 internal quantizer and the effect of segmentation on rate-distortion performance, while using the Hybrid Entropy Coder for both options.
	
	Fig.~\ref{fig:segmentation_test} illustrates the effect of segmentation along the X-axis on the selected images scenes. Peak Absolute Error (PAE) is equivalent to the Absolute Error Limit Constant ($A^*$) during band-independent error assignment. The selected PAE values represent scenarios of near-lossless (PAE=1,2,3,4) and lossy compression (PAE=8,15). Each image segment is compressed independently, then by summing the compressed segment sizes the total compression performance is measured in terms of bits-per-pixel (bpp). 
	All images are compressed with a specific combination of prediction mode and local sum type that yields optimal compression performance, according to the informational report~\cite{ccsds123_green_book} and our experiments (in the case of NASA's EMIT~\cite{keymuelen_EMIT_2023} image scene), as detailed in Table~\ref{tab:test_images}. The remaining parameters are kept the same across all images.	
	
	Results confirm the claims in~\cite{ccsds123_green_book} stating that the increase in data volume arising from partitioning an image into segments may be modest if image segments are not very small. Furthermore, for near-lossless compression the pre-quantization method provides competitive results to the CCSDS 123.0-B-2 internal quantization. The maximum difference between the two methods across all graphs of Fig.~\ref{fig:segmentation_test} never exceeds $0.6$ bpp, even during lossy compression scenarios, with an average difference ranging around $0.1$ to $0.2$ bpp.
	
	The rate-distortion graphs of Fig.~\ref{fig:rate_dist} demonstrate the effect of compression to the quality of the restored hyperspectral image using the PSNR and Structural Similarity Index Measure (SSIM)~\cite{SSIM_paper} metrics. While the PSNR is a common choice to quantify the reconstruction quality of compressed images, the SSIM provides a quality estimate closer to the human visual system (HVS).
	Compression quality is evaluated across all possible combinations of prediction modes and local sum types for all image scenes, allowing for a direct comparison of the compression quality between the two methods for each combination. Notably, this ex	periment exclusively considers wide local sums, as narrow sums were found to not outperform the equivalent wide sum option for any of the images.
	
	Regarding the SSIM metric, the majority of compressed images by both compression methods exhibit minimal quality loss even for compression bit rates below 1 bit-per-pixel. In terms of the PSNR metric, the degradation of image quality varies based on the combination of prediction mode and local sum type, while remaining above 70 dBs. 
	For some image sensors that exhibit significant streaking artifacts parallel to the y-axis direction (e.g. EMIT sensor), the reduced/column combination results in notably improved compression performance.

	When comparing the two quantization methods, the distinction between them tends to become larger at lower bit rates, while at higher bit rates they appear nearly identical.
	
	Table~\ref{tab:rate_dist_table} holds the maximum, minimum, and average absolute differences in PSNR between the pre-quantization and in-loop quantization methods. Bold text indicates the optimal combination of prediction mode and local sum type for each hyperspectral image (as shown in Table~\ref{tab:test_images}). Across all instrument sensors and for every combination of prediction mode and local sum type examined, the average difference in PSNR quality metric, is approximately around 1.5 dB. Noticeably, the maximum difference is observed at lower bit rates, whereas at higher bit rates, the quality is almost identical.
	
	Additionally, Table \ref{tab:pae1_2_psnr_ssim} depicts the exact PSNR and SSIM values for PAE=1,2, which is close to the tolerated noise level of the instrument's sensor, along with the compression performance in bpp. The PSNR and SSIM values showcase that for near-lossless compression at low error levels, the external quantization method provides equivalent image quality to the internal quantization method, with a small compression performance penalty.
	
	In summary, based on our comprehensive experimental results we conclude that the pre-quantization method is efficient and well-suited for near-lossless compression, where the quantization error is comparable to the instrument's sensor noise level, while allowing for high data-rate performance by leveraging the CCSDS 123.0-B-2 predictor in lossless mode along with the Hybrid Entropy Coder.
	
	\subsection{Hardware Implementation} 
	The proposed architecture of CCSDS 123.0-B-2 parallel compressor targets Xilinx Kintex-Ultrascale XCKU040-2FFVA1156E FPGA, and thus is directly transferable (in terms of implementation results), to the Xilinx Radiation-Tolerant XQRKU060 FPGA. Both the HCE IP core and the parallel compressor designs were verified using FPGA-in-the-loop based verification directly on the target device hosted on commercial Xilinx KCU105 development board, comparing results against golden data produced by bit-accurate software modeling the fixed-point arithmetic used at the external quantizer combined with the CCSDS 123.0-B-2 official golden model binaries provided by Centre National d'\'{E}tudes Spatiales (CNES).
	
	Implementation on the target device was performed using a configuration for the AVIRIS (680$\times$512$\times$224, 16bpppb) hyperspectral instrument, a typical hyperspectral sensor commonly used in the literature, using Xilinx Vivado 2022.1 for synthesis and place and route (PnR), optimizing for performance. A set of internal performance counters counting the total clock cycles passed from the first data that entered the IP Core, until the last transmitted compressed data packet was implemented to calculate throughput performance. 
	
	\begin{table*}[t]
		\centering
		\caption{Implementation statistics on the XCKU040 for CCSDS123.0-B-2 parallel design for AVIRIS images}
		\vspace{-4.5mm}
		\begin{center}
			\resizebox{\textwidth}{!}{\begin{tabular}{p{0.12\linewidth} p{0.04\linewidth} p{0.11\linewidth} p{0.11\linewidth} p{0.11\linewidth} p{0.11\linewidth} p{0.11\linewidth} p{0.11\linewidth}}
					\toprule
					\multirow{3}{*}{\textbf{Instrument}} & \multicolumn{7}{c}{AVIRIS} \\
					& \multicolumn{7}{c}{680x512x224, 16bpppb} \\
					& \multicolumn{7}{c}{(\texttt{yellowstone\_sc00})}\\
					\midrule
					\textbf{Cores} & & \multicolumn{1}{c}{1 core} & \multicolumn{1}{c}{2 cores} & \multicolumn{1}{c}{3 cores} & \multicolumn{1}{c}{4 cores} & \multicolumn{1}{c}{5 cores} & \multicolumn{1}{c}{6 cores}\\
					\midrule
					\multirow{4}{*}{\textbf{Device Resources$^{(1)}$}}
					& LUT  &  12114 (5.00\%) & 24714 (10.20\%) & 36108 (14.90\%) & 47664 (19.66\%) & 58905 (24.30\%) & 69940 (28.85\%)\\
					& FF   &  11995 (2.47\%) & 23883 (4.93\%)  & 34946 (7.21\%)  & 46584 (9.61\%) & 57250 (11.81\%) & 68726 (14.18\%)\\
					& DSP  &  24 (1.25\%)    & 48 (2.50\%)     & 72 (3.75\%)     & 96 (5.00\%)    & 120 (6.25\%)    & 144 (7.5\%)\\
					& BRAM &  86 (14.33\%)  & 254 (42.33\%)   & 308 (51.33\%)   & 264 (44.00\%)   & 272 (45.33\%)   & 326 (54.33\%)\\
					\midrule
					\textbf{Frequency} & & 285 MHz & 280 MHz & 275 MHz & 265 MHz & 275 MHz & 265 MHz\\
					\midrule
					\textbf{Power (W)$^{(2)}$}&  & 1.68 W & 3.73 W & 4.91 W & 4.46  W & 5.21 W & 6.12 W\\
					\midrule
					\textbf{MSamples/s}&  & 285 & 560 & 825 & 1060 & 1375 & 1590\\
					\midrule
					\textbf{Gbps @16bpppb}&  & 4.56 & 8.96 & 13.2 & 16.96 & 22 & 25.44\\
					\bottomrule
					\multicolumn{8}{l}{$^{(1)}$ Excluding resources from SpaceFibre IP Core and glue logic}\T\\
					\multicolumn{8}{l}{$^{(2)}$ Excluding power from SpaceFibre IP Core and GTH transceivers}
			\end{tabular}}
		\end{center}
		\label{tab:ccsds123b2_resources_aviris}
		\vspace{-4.5mm}
	\end{table*}
	
	Implementation results from one up to six parallel HCE cores are shown in Table~\ref{tab:ccsds123b2_resources_aviris}. The design uses two clocks, one system clock at maximum achievable frequency shared among the HCE cores, AXI4-Stream and APB peripherals and a 156.25 MHz clock required by the SpaceFibre IP Core handling clock-domain-crossing for the AXI4-Stream and APB interfaces internally.
	
	A single core configuration achieves 285 MHz of maximum operational frequency and data-rate of 285 Msamples/s (4.56 Gbps), while a six core configuration is clocked at 265 MHz having 1590 MSamples/s (25.44 Gbps). 
	The increasing number of cores introduces higher complexity and routing congestion to the Vivado PnR tool, which could not achieve timing closure for the same maximum frequency regardless of the number of cores, leading to small maximum frequency drops.
	Each SpaceFibre single-lane link has effective transmission throughput of 5 Gbps for the targeted technology. Transmission throughput gradually increases as more lanes are added to the link. Target device supports up to a dual-lane link providing 10 Gbps of transmission throughput. However, CCSDS 123.0-B-2 functionality with scalable throughput is achieved as long as SpaceFibre interface and FPGA multi-gigabit transceiver technology can provide the necessary bandwidth. 
	
\begin{figure*}[t]
		\centering
		\subfloat[]{
			\includegraphics[width=0.54\linewidth]{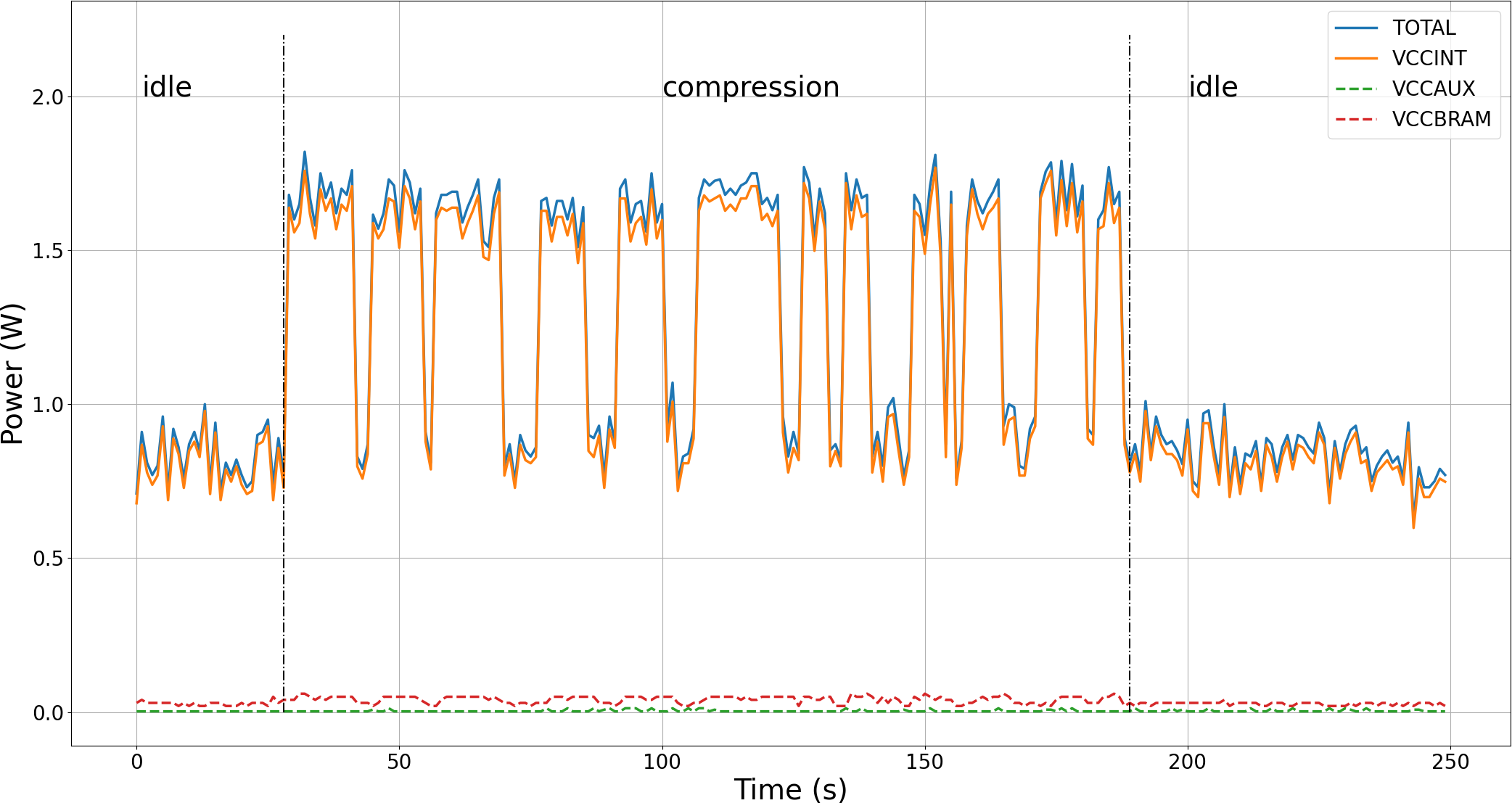}
			\label{fig:power_graphs}
		}
		\subfloat[]{
			\includegraphics[width=0.41\linewidth]{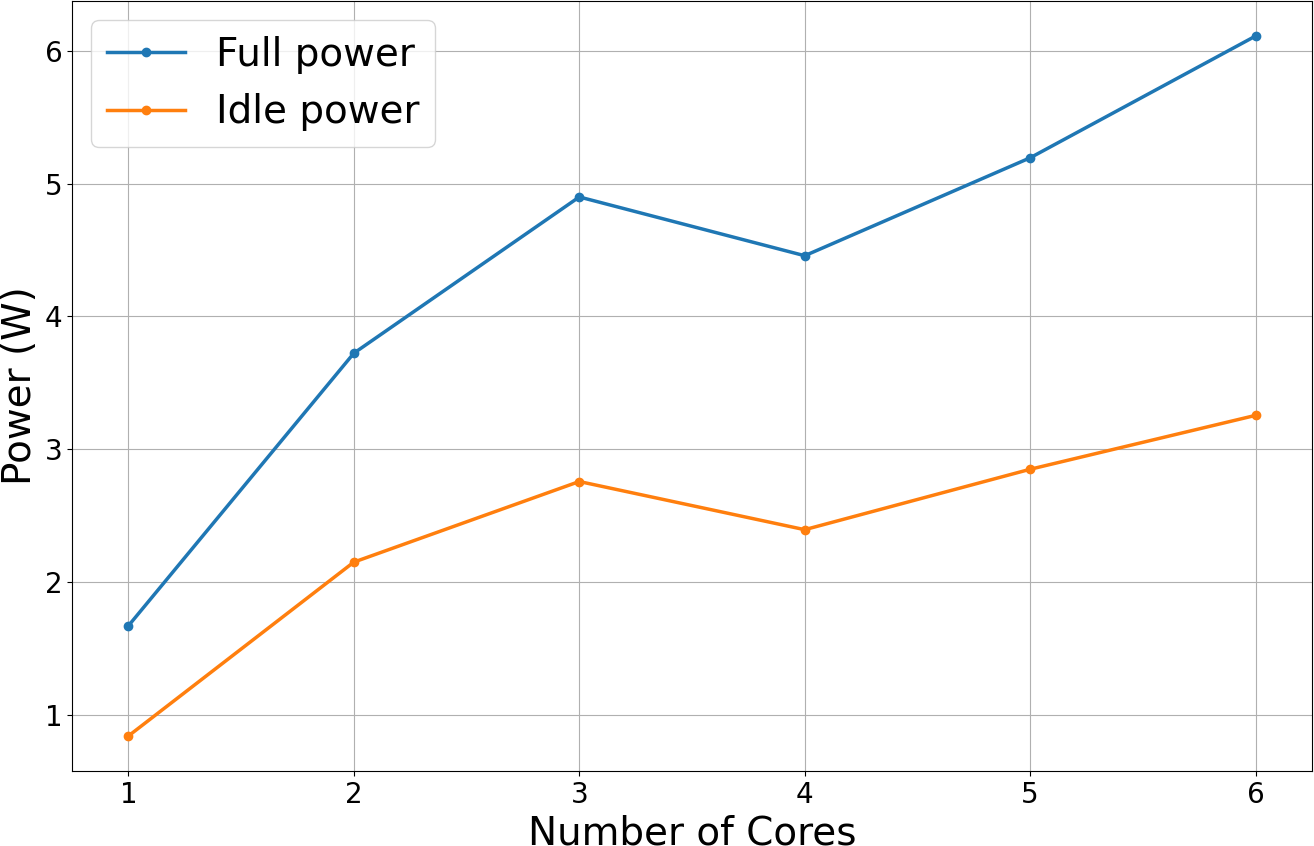}
			\label{fig:power_all_cores}
		}
		\caption{Power measurement visualized results: (a) Visualized power measurement by SYSMON during continuous configuration and compression operation of single core compressor, (b) Power consumption during idle and compression operation for parallel compressor from 1 to 6 cores}
		\vspace{-6.0mm}
	\end{figure*}

	The power consumption is also accurately measured using the Kintex Ultrascale FPGA System Monitor (SYSMON) displayed over the UART2 connection in order to evaluate the power efficiency in terms of performance-per-watt. The use of SYSMON enables for realistic power measurement during device operation, in contrast to commonly used power estimation techniques (e.g. using Switching Activity Interchange Format (SAIF) files during Post-Synthesis Simulation), where the actual and estimated power consumption may differ. Fig.~\ref{fig:power_graphs} demonstrates the power measurements obtained for the single core compressor, excluding GTH transceivers and SpaceFibre IP core power consumption, during idle and compression states. Fig.~\ref{fig:power_all_cores} depicts the power consumption from one up to six parallel cores. The power-efficiency, for the AVIRIS yellowstone image dimensions, for one and six cores is 2.71 Gbps/Watt and 4.16 Gbps/Watt, respectively.
	
	\subsection{Design Verification and Validation}
	The verification of the HCE IP core design involved simulation-based verification at VHDL RTL using Mentor Questa, targeting 100\% VHDL code coverage (statement, branch, FSM and condition), with software golden model as reference. 
	The testing framework relies on the VUnit~\cite{VUnit} Python testing framework and a set of Python scripts. 
	Test campaigns, described in test files in this framework, include different test images, compile time and run-time parameters. 
	The test scripts interpret these parameters to run the CNES golden compressor executable, generating the verification data.
	Then, a VUnit testbench, implemented as pass/fail test, is invoked within the Questa simulator with automatic checking, comparing test results with golden responses.
	
	Both the HCE IP core and the parallel compressor were also verified using FPGA-in-the-loop (FIL) based verification. The verification and validation set-up is built around the SpaceFibre test equipment interfacing the Xilinx KCU105 board. The set-up includes the Electronic Ground Support Equipment (EGSE) PC hosting a STAR-Ultra PCIe board which is connected to the KCU105 development board using QSFP to SFP+ cable assembly. SpaceFibre interface VHDL IP Cores are also implemented in the XCKU040 FPGA hosted in KCU105 board to provide AXI4-Stream interface with the Compressor IP Core data inputs and compressed output over a single or multiple data Virtual Channel (VC) according to the number of cores used. A single-lane SpaceFibre link able to provide 6.25 Gbps (effective 5.0 Gbps) data-rate, while a dual-lane link provides 12.5 Gbps (effective 10 Gbps). KCU105 development board supports up to two Spacefibre lanes which is sufficient to demonstrate the architecture for one and two parallel cores. The achieved data-rate performance was verified, validated and demonstrated using the internal performance counters, as well as, using metering applications developed and executed on the STAR Dundee EGSE PC.
	
	FIL-based verification and validation was performed using the AVIRIS hawaii (614x512x224 @14bpppb), maine (680x512x224 @14bpppb) and yellowstone scene 0 (680x512x224 @16bppb) hyperspectral images. Test campaigns containing an exhaustive combination of all Predictor and Encoder parameters were applied with band-independent absolute error. Absolute error limit constant, $A^*$ was set to 0,1,2 and 3 for all test cases in order to validate for lossless and near-lossless functionality. A total of four test campaigns, one for each absolute error limit constant, containing more than 4000 test cases for each of the 3 selected images, were applied to eliminate design errors, as well as for validating in real conditions using the provided equipment.
	
	The test campaigns were executed in an automated fashion by generating the configuration register values based on the compression parameters of each test and adding them to the corresponding register addresses on RMAP address space. Control register is accessed in between the tests in order to re-configure the registers and initiate the compression. Data transfers from the SpaceFibre VCs is performed by custom application which was developed based on the provided STAR-System API, and called by the Python scripts. Finally, compression results are compared against the golden reference.
	
	Moreover, a compressor design with 2 parallel HCE IP cores has also been validated on an AIRBUS D\&S breadboard hosting an XQRKU060 device has been demonstrated as the compressor element of the High-Speed Data Chain (HSDC) system demonstration in the framework of H2020 Hi-SIDE project (\url{https://www.hi-side.space/hi-side}). Thus, the proposed architecture is directly transferable to the Xilinx Radiation-Tolerant Kintex UltraScale XQRKU060 space-grade devices for space deployments.
	
	\subsection{Comparison with Previous Works}	
	To date, there are few known FPGA implementations of CCSDS 123.0-B-2 in literature. Table~\ref{tab:compare_accels} summarizes known implementations of CCSDS 123.0-B-2 standard in VHDL in comparison to our work. The Fast Lossless Extended (FLEX) algorithm~\cite{Klimesh_flex_2005, Klimesh_flex_2006, keymeulen_flex_2016}, is the algorithmic predecessor of CCSDS 123.0-B-2 with the Hybrid Entropy Coder being an extension of the FLEX’s original Hybrid Entropy Coder, therefore implementations of FLEX can be considered for comparison purposes. The NASA JPL implementation by Keymeulen~et~al.~\cite{keymeulen_2018_obpdc, keymeulen_ngis_2018} as a part of a complete avionics system for data acquisition, cloud screening, and data compression implements compression with FLEX. Due to the complexity and data dependencies in near-lossless mode, FLEX does not achieve a high performance in a single core, as opposed to other lossless-only compressors. Regardless, the authors implement segmentation across the Y-axis to increase throughput performance and present a variant of FLEX in an airborne demonstration using COTS parts. 
	A software component on a COTS PC performs real-time data analysis and schedules data movements between sensor, FPGA and CPU over PCIe.
	
	Recently, another FLEX implementation was included as the compression engine (containing 3 parallel compression cores) of the focal plane interface electronics - digital (FPIE-D) Xilinx Zynq-based data acquisition, cloud-screening, compression, storage and downlink computing system developed for the NASA Earth Surface Mineral Dust Source Investigation (EMIT) instrument~\cite{keymuelen_EMIT_2023}. The instrument acquires 1280 cross-track by 328 band images, comprising a complete frame by co-adding 32 spatial slices in the along-track direction.	
	
	\begin{table*}[t]
		\caption{Comparison of CCSDS 123.0-B-2 FPGA Accelerators}
		\begin{center}
			\vspace{-1.5mm}
			\resizebox{0.95\textwidth}{!}{\begin{tabular}{lcccc|ccc}
					\toprule
					& \multicolumn{4}{c|}{\textbf{Single-Core Accelerators}} & \multicolumn{3}{c}{\textbf{Parallel Accelerators}} \B \\
					\hline
					& Keymeulen~et~al.\cite{keymeulen_2018_obpdc} & Keymeulen~et~al.\cite{keymuelen_EMIT_2023} & B\'{a}scones~et~al.~\cite{bascones2022} & This work &  Keymeulen et al.~\cite{keymeulen_ngis_2018} &Keymeulen~et~al.\cite{keymuelen_EMIT_2023} & This work \T\\
					\hline
					\textbf{Image size}       & \multirow{2}{*}{640,480,480} & \multirow{2}{*}{1280,32,328} & \multirow{2}{*}{680,512,224} & \multirow{2}{*}{680,512,224} & \multirow{2}{*}{640,480,480} & \multirow{2}{*}{1280,3x32,328} &  \multirow{2}{*}{680,512,224} \T\\
					\textbf{($N_x,N_y,N_z$)}   & & & & & & & \B\\
					\hline
					\textbf{Pixel Order}       & BIP & BIP  & BIP$^{(1)}$ & BIP & BIP & BIP & BIP \T \\
					\hline
					\textbf{LUTs}              & 73514 & - & 16458 & 12114 &  297807 & - & 69940 \T\\
					\textbf{FFs}               & 82056 & - & 15707 & 11995 &  260750 & - & 68726 \T\\
					\textbf{DSPs}              & 31    & - & 30    & 24    &  465    & - & 144   \T\\
					\textbf{BRAMs}             & 60    & - & 188   & 86    &  556    & - & 326   \T\\ 
					\hline
					\multirow{2}{*}{\textbf{Target Device}} & Virtex-7 & Zynq 7000 & Kintex~Ultrascale & Kintex~Ultrascale & Virtex-7 & Zynq 7000 & Kintex Ultrascale \T\\
					& VX960T   & XC7Z100 & XQRKU060          & XCKU040           & VX960T   & XC7Z100 & XCKU040\\
					\hline
					\textbf{Power (W)}     & 7.84$^{(2)}$ & - & 1.21$^{(2)}$ & 1.68 & 11.40$^{(2)}$ & - & 6.12 \T\\
					\hline
					\textbf{Parallelism}   & 1 & 1 & 1 & 1 & 15 & 3 & 6 \T\\
					\hline
					\textbf{Throughput}    & \multirow{2}{*}{3.4} & \multirow{2}{*}{7.7} & \multirow{2}{*}{284.5} & \multirow{2}{*}{285} & \multirow{2}{*}{106} & \multirow{2}{*}{21} & \multirow{2}{*}{1590} \T \\
					\textbf{(MSamples/s)} & & & & & & &\\  
					\bottomrule
					\multicolumn{4}{l}{$^{1}$ Use internal re-ordering to Frame Internal Interleaved-by-Diagonal (FID)} \T\\
					\multicolumn{4}{l}{$^{2}$ Authors provide power estimation, not power measurement} \\
			\end{tabular}}
		\end{center}
		\label{tab:compare_accels}
		\vspace{-8.0mm}
	\end{table*}
	
	A VHDL implementation of CCSDS 123.0-B-2 in B\'{a}scones~et.~al~\cite{bascones2022} achieved 4.0 Gbps @ 250MHz targeting XQRKU060 FPGA, but with a significant footprint in BRAM resources (about 41\% for an AVIRIS-NG configuration) due to an extensive pixel reordering scheme that requires to buffer $N_z^2$ (spectral dimension) pixels to eliminate the data dependencies across the z-axis during BIP ordering. This significant BRAM footprint limits the applicability of segment-level parallelism that can be exploited to achieve very-high data-rate, on-board payload hyperspectral image compression on hundreds of spectral bands, as required for several next generation space missions. Moreover, the implementation in~\cite{bascones2022} is not standard-compliant since it does not consider band-dependent values for compression parameters, that if implemented would further increase BRAM resources.
	Furthermore, the pixel reordering scheme introduces a high latency (requires $N_z^2$ cycles) preventing its viability for real-time (on-the-fly) compression. 
	
	The first implementation of the CCSDS 123.0-B-2 standard was developed with High-Level Synthesis (HLS) methods by Barrios et al. in~\cite{barrios_hls_2021} targeting a Xilinx Kintex Ultrascale XKCU040 FPGA device. The IP core follows the BIL pixel order featuring both the near-lossless Predictor and the Hybrid Entropy Coder achieving data-rate of 17.86 MSamples/s. 	
	Recent work by Sanchez et.al in~\cite{sanchez_2022} showed that the quantization stage can be entirely omitted from the prediction feedback loop through a mathematical derivation, without affecting the compression results. By applying those optimizations in~\cite{barrios_hls_2021} in a simulation environment, the data-rate is theoretically improved to 125 Msamples/s achieving 1 sample-per-cycle throughput.
	
	The following works feature CCSDS 123.0-B-2 implementations on various other hardware platforms. In~\cite{lopez_cueva_evaluation_2021} Lopez~et~al. present a parallel software implementation of the near-lossless CCSDS 123.0-B-2 standard for the evaluation of the RC64 many-core rad-hard processor~\cite{ginosar_rc64_2016}. However, they implement only the Sample Adaptive Entropy Coder while the Hybrid Entropy Coder was not considered due to implementation challenges related to throughput performance. This parallelization scheme achieves high speed-up when all 64 cores are used, with maximum throughput of 0.45 MSamples/sec, and limited performance in the presence of idle cores. In~\cite{trohin_parallelization_2020} Trohin~et~al. propose parallel implementations of both CCSDS 123.0 Issue 1 and 2 in software with OpenMP targeting different space qualified CPUs (i.e. GR740, LS1046). Their approach suggests ways of splitting data and assigning jobs among the available CPU cores, for both lossless and near-lossless Predictor and Hybrid Entropy Coder.  
	
	To date, there are no known parallel FPGA implementations for the CCSDS 123.0-B-2 standard. On the contrary, the lossless CCSDS 123.0-B-1 standard has seen plenty of parallel implementations in a variety of FPGA devices that are worth mentioning, since lossless compression is also an option of the CCSDS 123.0-B-2.
	
	A parallel implementation of CCSDS 123.0-B-1 targeting FPGA technology was proposed by B\'{a}scones et al.~\cite{bascones_parallel_2017}. It consists of several parallel cores that operate independently by processing samples from a fixed subset of bands followed by a serial packing operation. By fixing the subset of bands processed by each core, throughput degradation can be introduced when the number of bands is not divisible by number of cores, since this requires stalling of several cores when processing the last samples of each pixel. The serial nature of the final packing stage can create a significant throughput bottleneck for a large number of parallel cores. The throughput achieved targeting a powerful Virtex-7 device (XC7VX690) was of 219.4 MSamples/sec for 7 compression cores employed in parallel.
	
	In~\cite{orlandic_123b1_parallel_2019} Orlandi\'{c}~et~al. proposed a parallel implementation, building up from their previous work in~\cite{fjeldtvedt_123b1_2018}, where the CCSDS 123.0-B-1 single core is adapted for parallel processing and by organizing and implementing several compression pipelines in parallel. The data routing limitations between Predictor-Encoder pairs and the packing operation in~\cite{bascones_parallel_2017} are successfully overcome, increasing the overall performance with the use of a fine-grain parallelism scheme, with $N_p$ Predictor-Encoder pairs, scheduled to process $N_p$ samples in parallel, feeding into a $N_p$ -input packer component. Since the output bus width is at most 64-bit according to the standard, the throughput performance depends on the compressed bitrate (compression ratio) and does not scale beyond a certain bitrate depending on image statistics. The implementation in~\cite{orlandic_123b1_parallel_2019} targets a Zynq-7035 SoC device (Kintex-7 technology) and achieves 750 Msamples/s. Moreover, it is highly resource efficient by sharing central difference, weight and accumulator store and spectral slice buffering between the parallel pipelines, as well as, by using RTL generics for image and compression parameters that are fixed at compile time.
	
	Similar segmentation schemes to our approach have also been presented in the literature~\cite{keymeulen_ngis_2018,rodriguez_SoC_2019,tsigkanos_SoC_2020} to exploit data parallelism and improve the error containment. Rodr\'{i}guez et al.~\cite{rodriguez_SoC_2019} used ARTICo3~\cite{rodriguez_artico3_2018} to schedule a number of compressors on the FPGA, compressing blocks of the image in parallel. Due to limitations in the ARTICo3 framework in the memory per accelerator, the authors use a square block partitioning of the image (across the X- and Y-axes) which leads to smaller memory footprint. The implementation follows BSQ pixel order and achieves 67.04 Msamples/s throughput on a Kintex-7 device using 16 compressor cores.
	
	Finally, the parallel implementation of the CCSDS 123.0-B-1 standard presented by Tsigkanos~et~al. in~\cite{tsigkanos_SoC_2020}, building from their previous work~\cite{tsigkanos_123b1_2018}, offers the fastest implementation of the standard to-date. This parallel design exploits image segmentation to achieve very-high throughput (1387 Msamples/s) targeting a COTS Xilinx Kintex 7Z045 FPGA SoC device using the embedded ARM processor for scheduling and data moving on the FPGA fabric for 5 parallel compression cores. Segmentation along the Y-axis in a real-time compression memory architecture requires four times the size of an image in external DRAM due to double buffering requirements. The scalability is also limited to 5 cores by the Zynq-7000 SoC PL DRAM bandwidth limit. 
	
	\section{CONCLUSIONS}	
	This contribution introduces a scalable, parallel architecture and its implementation for CCSDS 123.0-B-2 based compression leveraging segmentation along the X-axis of the spectral cube, for the first time in literature.
	The proposed architecture for a single Hyperspectral Compression Engine (HCE) bypasses the internal quantizer data-rate performance bottleneck of CCSDS 123.0-B-2 by employing external, hardware efficient quantization, operating the Predictor in lossless mode and benefiting from a high data-rate performing Hybrid Entropy Coder~\cite{chatziantoniou_taes_2022} to mitigate the relocation of critical path from the Predictor to the Hybrid Entropy Coder. The external quantization method delivers competitive compression results, standing out as a viable option for near-lossless compression when quantization error is close to the acceptable noise level of the instrument's sensor.
	
	The introduced architecture is developed in VHDL and it is verified in simulation environment reaching very high code coverage, as required by institutional space missions. It is also validated and demonstrated on a commercially available Xilinx KCU105 development board hosting a Xilinx Kintex Ultrascale XCKU040 SRAM FPGA and using state-of-the-art SpaceFibre serial link interface IP Cores and test equipment to be suitable for space deployments. Moreover, the architecture has been validated and demonstrated on a AIRBUS D\&S breadboard hosting an XQRKU060 device, as the compression element of the H2020 Hi-SIDE High-Speed Data-Chain project. 
	A single HCE achieves a constant throughput performance of 285 MSamples/s (4.56 Gbps) at 1.68W while the use of six parallel compression engines achieves 1590 MSamples/s (25.44 Gbps) at 6.12W, measured on a full breadboard system. The maximum achievable performance is only limited by the available FPGA resources and the high-speed serial interface technology.
	
	To the best of authors' knowledge this is the first power efficient parallel implementation of CCSDS 123-B-2 standard to achieve the highest data-rate performance for near-lossless compression functionality, targeting a space-grade platform for future institutional missions and next-generation remote sensing payloads. The maximum achievable performance is limited only by the available FPGA resources and the high-speed serial interface technology.
	The HCE IP Core is expected to gain flight heritage in 2025 integrated in the SRAM FPGA of the Payload Data Processing Unit of the ERMIS space mission under the "GREEK CUBESATS IN-ORBIT VALIDATION PROJECTS" program.
	
	\bibliographystyle{IEEEtran}
	\bibliography{references}

\end{document}